\documentclass[
  10pt, aps, prl, amsmath, amssymb, floatfix, twocolumn,
  superscriptaddress, nobibnotes,
  longbibliography
]{revtex4-2}
\usepackage[dvipsnames]{xcolor}
\definecolor{webblue}{HTML}{2D3092}
\usepackage[
  colorlinks,
  linkcolor=webblue,
  citecolor=webblue,
  urlcolor=webblue
]{hyperref}
\usepackage[capitalize,noabbrev]{cleveref}
\usepackage{mathtools}
\usepackage{bm}
\usepackage{graphicx}
\graphicspath{{./}}
\usepackage{tikz}
\usepackage{stackengine}
\usepackage{braket}
\usepackage[caption=false]{subfig}
\usepackage{comment}
\usepackage{chemformula}
\usepackage[final]{microtype}
\usepackage[normalem]{ulem}
\usepackage{mathrsfs}
\newcommand{\prlparagraph}[1]{\textit{#1}---}
\newcommand{\bk}{\boldsymbol{k}}
\newcommand{\bq}{\boldsymbol{q}}
\newcommand{\br}{\boldsymbol{r}}
\newcommand{\bn}{\boldsymbol{n}}
\newcommand{\bmvec}{\boldsymbol{m}}
\newcommand{\dd}{\mathrm{d}}
\newcommand{\Tr}{\operatorname{Tr}}
\newcommand{\BZ}{\mathrm{BZ}}
\newcommand{\FS}{\mathrm{FS}}

\newcommand{\slg}{{}^{2}4/{}^{1}m}

\makeatletter
\newcommand{\supplementarytableofcontents}{%
  \begingroup
  \section*{Contents}%
  \@starttoc{stoc}%
  \endgroup
}
\newcommand{\suppsection}[1]{%
  \section{#1}%
  \addcontentsline{stoc}{section}{\protect\numberline{\thesection}#1}%
}
\newcommand{\suppsubsection}[1]{%
  \subsection{#1}%
  \addcontentsline{stoc}{subsection}{\protect\numberline{\thesubsection}#1}%
}
\makeatother

\usepackage{makerobust}
\newcommand{\makeauthor}[2]{\newcommand{#1}[1]{{%
  \protect%
  \color{#2}{%
    \bfseries%
    \begingroup\escapechar=-1\edef\x{\endgroup\string#1}\x:%
  }\itshape{} ##1}}%
  \MakeRobustCommand#1}

\makeauthor{\sm}{red}
\makeauthor{\mk}{Purple}
\makeauthor{\ji}{blue}
\makeauthor{\lk}{BrickRed}
\makeauthor{\md}{ForestGreen}

\makeatletter
\newcommand*{\encircled}[1]{\relax\ifmmode\mathpalette\@encircled@math{#1}\else\@encircled{#1}\fi}
\newcommand*{\@encircled@math}[2]{\@encircled{$\m@th#1#2$}}
\newcommand*{\@encircled}[1]{%
  \tikz[baseline,anchor=base]{\node[draw,circle,outer sep=0pt,inner sep=.2ex] {#1};}}
\MakeRobustCommand\encircled
\makeatother

\begin{document}

\title{Electronic and magnonic nematic director in mirrorless \texorpdfstring{\(C_4\)}{C4} altermagnets}

\author{Sarbajit Mazumdar}
\author{Matteo D\"urrnagel}
\author{Jonas Issing}
\author{Jannis Seufert}
\author{Tobias M\"uller}
\author{Lennart Klebl}
\author{Ronny Thomale}
\author{Michael Klett}
\email{michael.klett@uni-wuerzburg.de}
\affiliation{Institut f\"ur Theoretische Physik und Astrophysik and W\"urzburg-Dresden Cluster of Excellence ctd.qmat, Julius-Maximilians-Universit\"at W\"urzburg, Am Hubland Campus S\"ud, W\"urzburg 97074, Germany}

\date{\today}

\begin{abstract}
Crystalline mirror or glide lines pin the nodes of the spin splitting in typical \(d\)-wave altermagnets, and thereby fix their \(d_{xy}\) or \(d_{x^2-y^2}\) nodal structure.
In mirrorless \(C_4\) altermagnets, the carrier density controls, at fixed magnetic order, the relative weight of the coexisting \(d_{xy}\) and \(d_{x^2-y^2}\) harmonics at the Fermi level, characterized by a nematic director whose formalism also applies to chiral magnons in the insulating phase.
From first-principles studies, Hollandite \(\alpha\)-MnO\(_2\) in the C2 antiferromagnetic configuration  suggests itself as a material candidate where mirrorless \(d\)-wave altermagnetism is realized.

\end{abstract}

\maketitle


\prlparagraph{Introduction.}%
Collinear altermagnets are compensated magnets in which the two oppositely magnetized sublattices are related by a crystal or a projective symmetry rather than by a translation or inversion~\cite{Hayami2019,Yuan2020,Smejkal2022,Smejkal2022Landscape,Duerrnagel2026}.
Neglecting relativistic spin--orbit coupling (SOC), the electronic bands are fully spin polarized and split in momentum space without net magnetization, as observed in photoemission on several candidates with $d$- and $g$-wave spin splitting~\cite{Krempasky2024,Lee2024MnTe,Reimers2024,Ding2024CrSb}.
Altermagnets therefore carry spin-polarized currents without stray fields, and an electric field generates a transverse spin current whose polarization axis is set by the magnetic order~\cite{Naka2019,GonzalezHernandez2021}.
Usually the combination of spatial rotation and spin flip is cited as the origin of the harmonic character of the splitting, yet in fact it is the mirror and glide symmetries ultimately pinning the nodal planes~\cite{Smejkal2022,Roig2024}.

Along with the nodal planes, mirror and glide symmetries also fix which of the two channels, longitudinal or transverse, carries the spin current: in \(d\)-wave altermagnets they restrict the splitting to either \(d_{xy}\) or \(d_{x^2-y^2}\) character~\cite{Smejkal2022,Roig2024,Fernandes2024Nodal}, and the carrier density changes the magnitude of the spin response~\cite{GonzalezHernandez2021} but not its channel. 
This restriction is not intrinsic to altermagnetism: without mirror and glide lines, the two harmonics belong to the same symmetry sector and generically coexist~\cite{Le2026Catalog,Roig2024,Chakraborti2025ZeemanQG,Weber2025KRu4O8}.
Because they depend differently on momentum, the nodal lines bend, and the splitting has no single orientation.
On a given momentum-space contour, its quadrupolar character still defines a nematic director, which sets how a spin current divides into longitudinal and transverse parts.
Existing proposals move the nodes with SOC and magnetic fields~\cite{Fernandes2024Nodal}, control the spin polarization by gating, optical driving, and electric fields~\cite{Yarmohammadi2026SpinPol}, or switch spin--valley-polarized edge transport with a gate~\cite{Chen2026GateSwitchable}.
The orbital character and lattice geometry that set the non-universal harmonic ratio are generally difficult to modify \emph{in situ}.
In sufficiently thin samples, however, the carrier density can be tuned by electrostatic gating.
As the Fermi surface evolves with filling, it samples the two harmonics with different weights, even when the underlying spin-splitting texture remains fixed.
This redistributes spin current between longitudinal and transverse channels at fixed crystal structure and magnetic order, independent of SOC or external magnetic fields.

An analogous mechanism arises in magnetic insulators, where magnons carry spin even in the absence of mobile charge carriers and the excitation energy plays the role of the electronic filling.
Altermagnetic order splits magnons of opposite chirality~\cite{Smejkal2023Magnons,Issing2026Altermagnons}, as observed by inelastic neutron scattering in MnTe~\cite{Liu2024MnTeMagnon,Liu2026SwitchableChiral}.
The split magnons carry longitudinal and transverse spin currents in thermal gradients~\cite{Cui2023MagnonSSE}.
Their splitting reflects the symmetry of the exchange network, which can allow the same two in-plane $d$-wave harmonics.
Varying the excitation energy selects different constant-energy contours of the magnon bands and can therefore rotate the magnonic director at fixed exchange couplings and magnetic order.
These contours can be resolved by energy-dependent neutron scattering, while thermal transport samples a range of excitation energies.

In this Letter, we employ a minimal model of a mirrorless \(C_4\) altermagnet to formalize and quantify the nematic electronic and magnonic director as a function of tuning parameters.
In the metal, varying the carrier density rotates the electronic director across nearly the full range between the \(d_{xy}\)-only and \(d_{x^2-y^2}\)-only limits, with pronounced changes near Lifshitz transitions.
In the insulator, the magnonic director rotates with excitation energy, with the extent of this rotation depending on the strength of the same-sublattice exchange.
Because the hopping and exchange networks need not share the same harmonic ratio, electrons and magnons in the same compound can exhibit different directors.
We employ Hollandite \(\alpha\)-MnO\(_2\) to illustrate the nematic director formalism. For the C2 magnetic order proposed for the compound, our first-principles calculations reveal an electronically tunable director, while the dominant Heisenberg exchange couplings largely pin the magnonic one.

\prlparagraph{Mirrorless \(C_4\) altermagnets.}%
 We consider a collinear, compensated magnet with quasi-two-dimensional bands whose two magnetic sublattices are exchanged by a fourfold rotation \(C_{4z}\).
Without SOC, \(s_z\) is conserved, and the spin-group symmetry \([C_2\Vert C_{4z}]\), a fourfold rotation combined with spin reversal, relates the two spin sectors band by band, \(E_\uparrow(\bk)=E_\downarrow(C_{4z}\bk)\).
Applying it twice gives \(E_s(\bk)=E_s(-\bk)\). The spin splitting \(\delta E=E_\uparrow-E_\downarrow\) is therefore even in \(\bk\) and changes sign under \(C_{4z}\), so its lowest lattice harmonics are
\begin{equation}
  \delta E(\bk)\simeq a\,(\cos k_x-\cos k_y)+b\,\sin k_x\sin k_y ,
  \label{eq:splitting-general}
\end{equation}
of \(d_{x^2-y^2}\) and \(d_{xy}\) symmetry. The nodes follow from the spin Laue group~\cite{Smejkal2022} \(\mathcal R_s=[E\Vert H]\cup[C_2\Vert G-H]\), where \(H\) is the index-two subgroup of the crystallographic Laue group \(G\) that preserves each magnetic sublattice.
Every \(R\in G-H\) gives \(\delta E(R\bk)=-\delta E(\bk)\) and enforces spin degeneracy wherever \(R\bk\equiv\bk\) modulo a reciprocal lattice vector.
A sublattice-exchanging mirror or glide thus pins the nodes to its invariant lines, forcing \(a=0\) for an axial and \(b=0\) for a diagonal reflection~\cite{Roig2024,Durrnagel2024Lieb}.
Without vertical mirrors and glides, the plane group is \(p4\), and both harmonics belong to the same \(B\) representation of \(C_4\) and are allowed to mix~\cite{Le2026Catalog}.
Only the degeneracy at \(\Gamma\) and \(M\) remains enforced; elsewhere, microscopic details orient the nodal lines.
\prlparagraph{Spin nematic director.}%
Even for a fixed spin-splitting texture, different constant-energy contours sample the two harmonics with different weights.
We therefore characterize the spin splitting at each
energy through the geometry of the spin-resolved contours.
In a metal, the chemical potential \(\mu\) selects the
spin-resolved Fermi surface (FS).
We expand the angular distribution \(\mathcal L_s(\theta)\) of the contours of spin \(s=\pm1\) in harmonics \(e^{im\theta}\).
Momentum reversal allows only even \(m\), and \([C_2\Vert C_{4z}]\), which gives \(\mathcal L_+(\theta)=\mathcal L_-(\theta+\pi/2)\), cancels \(m\equiv0\pmod4\) in the spin difference.
The lowest remaining harmonic is the quadrupole (\(m=2\)), whose two components resolve the \(d_{x^2-y^2}\) and \(d_{xy}\) character, as do those of a traceless rank-two response tensor [Supplemental Material (SM)~\cite{SupplementalMaterial}, Sec.~\ref{sec:supp-quadrupole}]. We thus define the Fermi-surface quadrupole

\begin{equation}
\boldsymbol{\mathcal Q}=
\begin{pmatrix}
\mathcal Q_{x^2-y^2}\\
\mathcal Q_{xy}
\end{pmatrix}
=\sum_{s=\pm1}s\sum_\nu\oint_{\FS_{s\nu}}
\begin{pmatrix}
\cos2\theta_{\bk}\\
\sin2\theta_{\bk}
\end{pmatrix}\dd\ell,
\label{eq:Q-main}
\end{equation}
where \(\FS_{s\nu}\) is the \(\nu\)th disconnected Fermi contour
of spin \(s\), selected by the chemical potential \(\mu\),
\(\theta_{\bk}=\operatorname{atan2}(k_y,k_x)\)
is the polar angle in the \(\Gamma\)-centred zone
\(|k_x|,|k_y|\leq\pi\), and \(\dd\ell\) is the
arclength element. The orientation of the principal axes, defined modulo
\(\pi/2\), characterizes the spin nematic director.
The name refers to this quadrupolar form only:
unlike nematic order parameters and their spin-channel
counterparts
\cite{Oganesyan2001Nematic,Halboth2000,Yamase2004,Fradkin2010,
Yamase2005,Wu2007},
\(\boldsymbol{\mathcal Q}\) signals no additional order but probes how an
existing altermagnetic order appears at the Fermi energy.
The distance of the director from the nearest crystal diagonal,
\(\varphi=\tfrac12\operatorname{atan2}
(|\mathcal Q_{x^2-y^2}|,|\mathcal Q_{xy}|)\),
measures its character, from pure \(d_{xy}\)
(\(\varphi=0\)) to pure \(d_{x^2-y^2}\)
(\(\varphi=\pi/4\)).
For visual classification we call the response
\(d_{xy}\)-like for \(\varphi<0.06\pi\),
\(d_{x^2-y^2}\)-like for \(\varphi>0.19\pi\),
and mixed in between.

The same symmetry principles characterize electronic
spin transport. In the constant-relaxation-time limit
of the Kubo--Greenwood formula
\cite{Drude1900,Kubo1957,Greenwood1958,Calderin2017,Huhtinen2023},
\(\sigma^s_{ij}\propto\oint_{\FS_s}|\mathbf v|\,
\hat v_i\hat v_j\,\dd\ell\).
For a field along a crystal axis, the longitudinal and
transverse (spin-splitter) components of
\(\boldsymbol\sigma^z=\boldsymbol\sigma^\uparrow-
\boldsymbol\sigma^\downarrow\) form a velocity-weighted
quadrupole with the symmetry of \(\boldsymbol{\mathcal Q}\).
Its angle therefore follows \(\varphi\) only qualitatively
(Secs.~\ref{sec:supp-kubo}--\ref{sec:supp-conductivity-symmetry}).
\begin{figure}
  \centering
  \includegraphics[width=\linewidth]{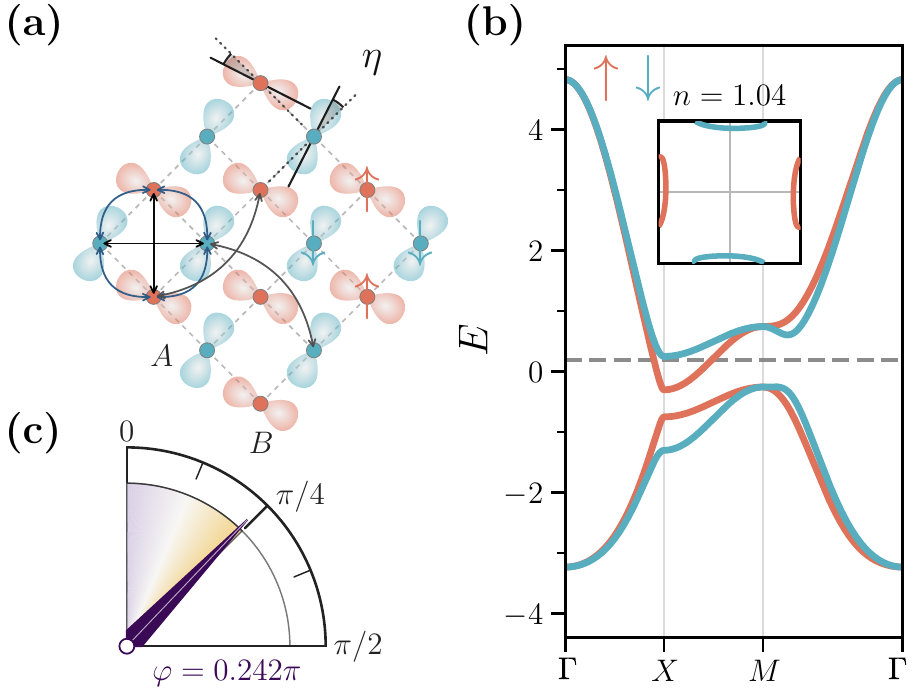}
    \caption{\textbf{Minimal mirrorless \(C_4\) altermagnet.}
    (a)~Sublattices \(A\) (blue, spin \(\downarrow\)) and \(B\) (red, spin \(\uparrow\)) with intersublattice hopping \(t'\) and same-sublattice hoppings \(t_{\mathrm L}\) (black, axial) and \(t_{\mathrm{Ru}}\) (grey, diagonal).
    Orbital lobes illustrate \(\eta=0.2\pi\); the wedge marks the rotation from the \(\eta=0\) axis (dotted).
    (b)~Spin-resolved bands at filling \(n=1.04\) and Fermi surface.
    (c)~Fermi-surface director of (b), \(\varphi=0.242\pi\), predominantly \(d_{x^2-y^2}\)-like. The sector is coloured from lilac (\(d_{xy}\), \(\varphi=0\)) to amber (\(d_{x^2-y^2}\), \(\varphi=\pi/4\)), as in all figures.
    Parameters: \(t'=1\), \(t_{\mathrm L} =0.4\,t'\sin^2\eta\), \(t_{\mathrm{Ru}}=0.4\,t'\cos^2\eta\), \(\Delta=0.5\,t'\).
     }
    \label{fig:model}
\end{figure}


\begin{figure}
  \centering
  \includegraphics[width=\columnwidth]{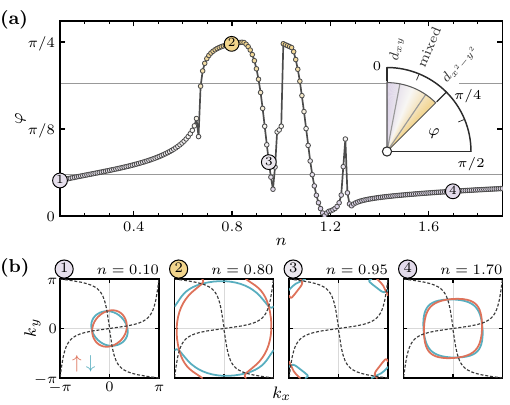}
  \caption{\textbf{Spin nematic director of the minimal model.}
  (a)~Director angle \(\varphi\) of the Fermi-surface quadrupole, Eq.~\eqref{eq:Q-main}, versus filling \(n\) at
  \(\eta=0.2\pi\). Symbols are coloured by \(\varphi\); grey lines mark the class bounds
  \(0.06\pi\) and \(0.19\pi\), numbered discs the fillings of (b). Inset: dial of
  Fig.~\ref{fig:model}(c) with colour scale and classes.
  (b)~Spin-resolved Fermi surfaces and nodal contours \(g(\bk)=0\) (dashed); discs coloured by \(\varphi\).
  Other parameters as in Fig.~\ref{fig:model}. 
  }
  \label{fig:compass}
\end{figure}

\prlparagraph{Minimal model.}%
To make the mechanism concrete, we introduce an intuitive minimal model that interpolates between the two textbook \(d\)-wave motifs, Lieb-type and rutile-type, at fixed magnetic order.
On a square lattice, the sites \(A\) and \(B\) carry opposite exchange fields \(\pm\Delta\) and are connected by nearest-neighbor hopping \(t'\) [Fig.~\ref{fig:model}(a)].
Two same-sublattice hoppings make the sublattices inequivalent: an axial \(t_{\mathrm L}\), along \(\hat x\) on \(A\) and \(\hat y\) on \(B\), as in effective Lieb-lattice models~\cite{Brekke2023,Durrnagel2024Lieb}, and a diagonal \(t_{\mathrm{Ru}}\), along \(\hat x-\hat y\) on \(A\) and \(\hat x+\hat y\) on \(B\), as in rutile-type structures~\cite{Smejkal2020CrystalHall,GonzalezHernandez2021}.
We interpolate between them with \(t_{\mathrm L}=t_0\sin^2\eta\) and \(t_{\mathrm{Ru}}=t_0\cos^2\eta\), and set \(t_0=0.4t'\) in Figs.~\ref{fig:model} and~\ref{fig:compass}.
The model has a simple geometric picture, sketched in Fig.~\ref{fig:model}(a): \(\eta\) rotates the lobes of an anisotropic orbital on each site from the diagonals (\(\eta=0\)), where they overlap with the \(t_{\mathrm{Ru}}\) neighbors, to the axes (\(\eta=\pi/2\)), where they overlap with the \(t_{\mathrm L}\) neighbors.
For every \(\eta\), \(C_{4z}\) carries the lobes on \(A\) onto those on \(B\), so the two sublattices stay related by \([C_2\Vert C_{4z}]\).
The endpoints retain a sublattice-exchanging glide (\(p4g\)) or diagonal mirror (\(p4m\)), which pin the nodes; at intermediate \(\eta\) the lobes form a pinwheel that breaks both, and only \(p4\) remains.
For conserved spin \(s=\pm1\),
\begin{equation}
  H_s(\bk)=d_0(\bk)\,\tau_0+d_x(\bk)\,\tau_x+\bigl[g(\bk)+s\Delta\bigr]\tau_z,
  \label{eq:pauli-H}
\end{equation}
with
\begin{equation}
\begin{aligned}
  d_0(\bk)&=t_{\mathrm L}(\cos k_x+\cos k_y)+2t_{\mathrm{Ru}}\cos k_x\cos k_y-\mu,\\
  d_x(\bk)&=4t'\cos\tfrac{k_x}{2}\cos\tfrac{k_y}{2},\\
  g(\bk)&=t_{\mathrm L}(\cos k_x-\cos k_y)+2t_{\mathrm{Ru}}\sin k_x\sin k_y.
\end{aligned}
\label{eq:form-factors-main}
\end{equation}
Here \(\tau_i\) act on the sublattice index, and the
sublattice asymmetry \(g\) contains exactly the two
harmonics of Eq.~\eqref{eq:splitting-general}
(Sec.~\ref{sec:supp-hamiltonian}).
Since the spin sectors see sublattice potentials
\(g\pm\Delta\), opposite-spin bands are degenerate on
the nodal lines \(g(\bk)=0\), independently of \(d_x\)
and \(\mu\) (Sec.~\ref{sec:supp-degeneracy}).
For intermediate \(\eta\), the hopping ratio
\(t_{\mathrm L}/t_{\mathrm{Ru}}\) determines the
orientation of the nodal lines away from the
symmetry-enforced nodes at \(\Gamma\) and \(M\). Filling only changes which part of this fixed texture
lies on the Fermi surface (Sec.~\ref{sec:supp-symmetry}). 

\prlparagraph{Filling dependence of spin nematic director.}%
Figure~\ref{fig:compass} follows the director through the band at \(\eta=0.2\pi\), with fixed nodal lines.
Small pockets around \(\Gamma\) see mainly the diagonal harmonic and are \(d_{xy}\)-like (panel~\encircled{1}).
Once the contours reach the zone boundary, the director swings to \(d_{x^2-y^2}\) even though \(t_{\mathrm{Ru}}>t_{\mathrm L}\) [panel~\encircled{2} and Fig.~\ref{fig:model}(b,c)], dips where the Fermi surface breaks into boundary pockets (panel~\encircled{3}), and returns to \(d_{xy}\) after the pockets reconnect (panel~\encircled{4}).
The rotation is thus nonmonotonic, with pronounced changes at Lifshitz transitions~\cite{Lifshitz1960,Blanter1994,Varlamov2021,Kang2026Lifshitz} and plateaus in between (Fig.~\ref{fig:supp-snapshots}).
The sweep through all three classes persists over a range
of hopping ratios (Fig.~\ref{fig:supp-phi-map}),
suggesting materials with comparable axial and diagonal
hopping amplitudes as promising candidates for
filling-driven reorientation.
The spin conductivity follows the same broad sequence, so the filling shifts the spin current between the longitudinal and transverse channels, and a ballistic four-terminal device computed with Kwant~\cite{Groth2014Kwant} shows the same redistribution (Secs.~\ref{sec:supp-velocity-quadrupole}--\ref{sec:supp-kwant}).
The filling-driven reorientation persists when
altermagnetic order arises spontaneously from interactions,
as confirmed by a slave-boson treatment within the tested
stability window~\cite{Kotliar1986,Li1989,Fresard1992,
Lechermann2007,Riegler2020,Seufert2021,Riegler2023,Klett2024,Issing2026Altermagnons,Mazumdar2026SB} 
(Secs.~\ref{sec:supp-sb} and~\ref{sec:supp-stability}).

\prlparagraph{Magnonic nematic director.}%
In the altermagnetic insulator at half filling, spin is carried by magnons of the two chiralities \(\Delta S^z=\pm1\).
We compute them for an onsite repulsion \(U\) in the random-phase approximation on the self-consistent Hartree--Fock state (HF+RPA)~\cite{Issing2026Altermagnons}, which gives their spectral weights \(W_{\pm1}(\bq,\omega)=-\pi^{-1}\operatorname{Im}\Tr\chi^{\mp\pm}(\bq,\omega)\) at \(\omega>0\) from the transverse spin susceptibilities (Sec.~\ref{sec:supp-magnon-rpa}).
Since \([C_2\Vert C_{4z}]\) exchanges the two chiralities, the chirality contrast \(\mathscr{C}=W_{+1}-W_{-1}\) is even in \(\bq\) and odd under \(C_{4z}\), similar to the electronic splitting \(\delta E(\bk)\), and its quadrupole
\begin{equation}
\boldsymbol{\mathcal Q}_m(\omega)=\int_{\BZ}\frac{\dd^2q}{(2\pi)^2}
\begin{pmatrix}\cos2\theta_{\bq}\\ \sin2\theta_{\bq}\end{pmatrix}
\mathscr{C}(\bq,\omega)
\label{eq:Qm-main}
\end{equation}
defines the magnonic director at excitation energy \(\omega\), with \(\theta_{\bq}\) the polar angle of \(\bq\) and the folded angle \(\varphi_m\) as analog to \(\varphi\).
For sharp magnons, \(\boldsymbol{\mathcal Q}_m\) compares the constant-energy contours of the two chiralities, as \(\boldsymbol{\mathcal Q}\) compares the two Fermi surfaces (Sec.~\ref{sec:supp-magnon-def}).

\begin{figure}
  \centering
  \includegraphics[width=\columnwidth]{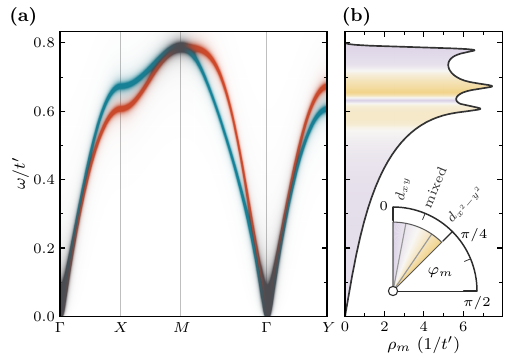}
  \caption{\textbf{Magnonic director in the insulator} (HF+RPA, \(n=1\), \(U=8t'\), \(\eta=0.24\pi\), \(t_0=0.8t'\)).
  (a)~Spectral weights \(W_{\pm1}(\bq,\omega)\) of the magnons with \(\Delta S^z=+1\) (orange) and \(\Delta S^z=-1\) (cyan); grey: both chiralities overlap.
  (b)~Magnon density of states \(\rho_m\) per unit cell, coloured by the director angle \(\varphi_m\) of the chirality contrast, Eq.~\eqref{eq:Qm-main}, evaluated as described in Sec.~\ref{sec:supp-magnon-def}. Inset: dial with colour scale and classes as in Fig.~\ref{fig:compass}(a).}
  \label{fig:magnon}
\end{figure}

At half filling and large \(U\), charge fluctuations are frozen out, and
expanding in \(t/U\) turns each hopping \(t_i\) into an antiferromagnetic
exchange \(J_i=4t_i^2/U\) on the same bond.
The magnon splitting stems from the same-sublattice couplings
\(J_{\mathrm L}\propto t_{\mathrm L}^2/U\) and
\(J_{\mathrm{Ru}}\propto t_{\mathrm{Ru}}^2/U\).
Because the hoppings enter squared, the splitting is weak for the parameters
of Fig.~\ref{fig:compass}, and the dominant diagonal hopping keeps
\(\varphi_m\) \(d_{xy}\)-like over most of the band.
To enhance the effect, we choose larger and more comparable hoppings in
Fig.~\ref{fig:magnon}, \(t_0=0.8t'\) and \(\eta=0.24\pi\)
(\(t_{\mathrm L}/t_{\mathrm{Ru}}\approx0.9\)), at \(U=8t'\)
(Sec.~\ref{sec:supp-magnon-rpa}).
The two chiralities then split along both axial and diagonal directions
[Fig.~\ref{fig:magnon}(a)].
At low energy, the contours are nearly circular around \(\Gamma\) and the
director is \(d_{xy}\)-like.
Near the zone boundary, slow magnons at two pairs of saddle points, at
\(0.61t'\) and \(0.67t'\), enhance the axial harmonic and produce the peaks in
the magnon density of states \(\rho_m(\omega)\) [Fig.~\ref{fig:magnon}(b)].
Between them, the contours open across the zone and the director turns rapidly
through diagonal and axial orientations; near the band top, they close around
\(M\) and \(d_{xy}\) character returns.

The magnon analogue of \(\boldsymbol\sigma^z\) is the chirality-resolved
spin-current kernel \(\Delta K(\omega)\) (Sec.~\ref{sec:supp-magnon-kernel}).
Its principal axis, which sets the ratio of longitudinal to transverse spin
transport, rotates from \(53^\circ\) at \(\omega=0.1t'\) to \(121^\circ\) at
\(\omega=0.75t'\), and the transverse component changes sign.
The corresponding localized-spin description
within linear spin-wave theory,  gives a similar rotation
(Sec.~\ref{sec:supp-magnon-lswt}).

\begin{figure}
  \centering
  \includegraphics[width=\columnwidth]{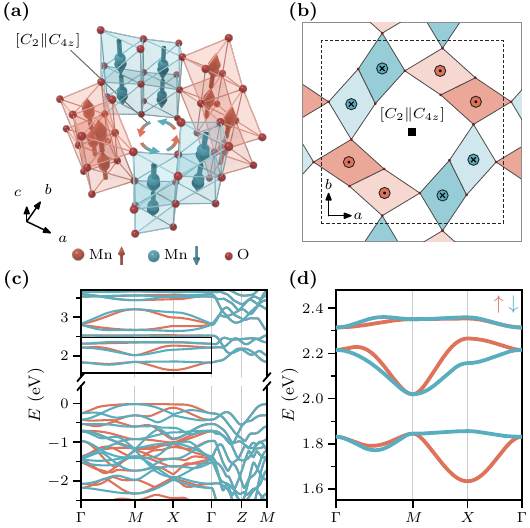}
  \caption{\textbf{\(\alpha\)-MnO\(_2\) in the C2 configuration} (PBE\(+U\), \(U=3\,\mathrm{eV}\), no SOC).
  (a)~Crystal structure: MnO\(_6\) octahedra of the spin-up (orange) and spin-down (cyan) double chains around a \(2\times2\) tunnel, with the Mn moments along \(\pm c\) (coloured arrows). Curved arrows: \([C_2\Vert C_{4z}]\), which maps each double chain onto the next one with opposite spin (colour change).
  (b)~Projection along \(c\): octahedra (darker: height \(0\); lighter: \(c/2\)), O (dots), moments along \(\pm c\) (dot/cross), conventional cell (dashed), and fourfold axis (square).
  (c)~Spin-resolved bands of the Mn-\(d\)--O-\(p\) manifold (orange: spin \(\uparrow\); cyan: spin \(\downarrow\)) relative to the valence-band maximum, with a broken energy axis in the gap; \(M=(2\pi/a,0,0)\), \(X=(\pi/a,\pi/a,0)\); \(k_z\) segment compressed (SM). Box: region enlarged in (d).
  (d)~Lowest conduction bands on the in-plane path.}
  \label{fig:mno2}
\end{figure}



\prlparagraph{Material realization.}%
The clear symmetry requirements for $d$-wave altermagnets with tunable nematic director allows for a straightforward search in material databases to identify suitable material candidates.
Importantly, a symmetry classification based on spin space groups (cf.~\cref{tab:supp-compass-groups}) identifies $\slg$ as the only spin Laue group featuring an in-plane director angle.
This is exactly the symmetry group enforced by the normal state Hamiltonian of \cref{eq:pauli-H}, but can also be realized dynamically, e.g., on the square-kagome lattice, where sublattice-selective magnetic instabilities can stabilize either \(d_{xy}\) or \(d_{x^2-y^2}\) altermagnetic order~\cite{Issing2026SquareKagome} and an admixture of both can be achieved in principle deep inside the symmetry broken phase.

We stick to the first scenario and scan the \textsc{MAGNDATA} database for suitable magnetic materials with a freely orientable
director~\cite{Gallego2016MAGNDATA}. In several of these cases, the mirrors are only slightly broken and the director is still parametrically pinned to a line close to the crystallographic axes despite the absence of vertical mirrors in \(G-H\).
One of the most promising candidates is hollandite
\(\alpha\)-MnO\(_2\), for which momentum-dependent
spin splitting was predicted by Noda \textit{et al.}~\cite{Noda2016MnO2}:
in its tetragonal structure (\(I4/m\)), double chains
of edge-sharing MnO\(_6\) octahedra run along \(c\)
and enclose \(2\times2\) tunnels
[Fig.~\ref{fig:mno2}(a,b)]; their pinwheel arrangement removes all vertical mirrors.

A magnetic transition is reported below $T_N = 24.5\,$K~\cite{Yamamoto1974MnO2}, and first-principle studies of the compound propose a collinear C2 antiferromagnetic ground state in the intermediate $U$ regime compatible with the small Neel temperature~\cite{Cockayne2012MnO2,Mahajan2022MnO2,Sharma2026MnO2}.
In this configuration, each double chain is
ferromagnetic and the moments alternate around each
tunnel, so the fourfold rotation about the tunnel
axis exchanges the magnetic sublattices.
For $U = 3\,$eV, the lowest conduction bands in [Fig.~\ref{fig:mno2}(c, d)] feature an appreciable spin splitting both along the diagonal \(\Gamma\)--\(X\) and the principal direction $\Gamma$--$M$. These splittings rule out nodes pinned to the axial and diagonal lines, and one can define the nematic director in the plane by integrating over the $z$-direction.

To harness these conduction electrons of insulating \(\alpha\)-MnO\(_2\) for spin transport, one can provide valence electrons via the 
photoexcitation that selects spin-conserving interband transitions by the photon energies.
In our first-principles calculations, the incident linear polarization maximizing the excess of photoexcited spin-up over spin-down conduction electrons rotates by about \(70^\circ\) between \(1.68\) and \(3.00\,\mathrm{eV}\) (note that these values inherit the PBE\(+U\) band gap).
Most of this reorientation occurs near \(2.9\,\mathrm{eV}\),
where the spin selectivity becomes weak
(Sec.~\ref{sec:supp-optical}).


Magnons in $\alpha$-\ch{MnO2} are expected to behave differently: As they emerge from localized Mn-3d spins, the dominant exchange paths form a network with an approximate diagonal mirror (broken in the crystal structure by the distorted \ch{O6} octahedra; Sec.~\ref{sec:supp-mno2-magnons}), so the magnonic director in $\alpha$-\ch{MnO2} points predominantly to $d_{xy}$ regardless of frequency. This feature can already be seen at the electronic band structure level, where the lowest conduction band, predominantly of
Mn-\(3d\) character, exhibits particularly strong
spin splitting along the diagonal \(\Gamma\)--\(X\). Only the valence band (which carries O-\(2p\) character) splits strongly along both $\Gamma$--$X$ and $\Gamma$--$M$ (see \cref{fig:fatbands}), but the magnetic moment is carried by Mn-\(3d\).

\prlparagraph{Conclusion.}%
In mirrorless \(C_4\) altermagnets, symmetry allows the \(d_{xy}\) and \(d_{x^2-y^2}\) harmonics to coexist, so a spin-resolved response can reorient at fixed magnetic order.
The underlying mechanism is a redistribution of weight in momentum space.
Electrons and magnons offer complementary routes: in a metal, the filling changes the states available for transport and can redistribute spin current between the longitudinal and transverse channels; in an insulator, the excitation energy selects the momentum distribution of the two magnon chiralities.

The absence of vertical mirrors permits this reorientation, but the microscopic Hamiltonian governing each excitation determines its extent.
Electrons follow the hopping amplitudes, magnons the exchange couplings.
In \(\alpha\)-MnO\(_2\) with the proposed C2 order, the electronic response reflects the absence of vertical mirrors in the crystal, whereas an approximate mirror of the dominant exchange network nearly pins the magnon spin-current axis.
This distinction suggests a microscopic criterion for materials with strongly tunable magnonic responses: the connectivity and strengths of the dominant exchange paths, and not only the crystal structure, must break the mirrors.
Beyond naturally occurring compounds, designer quantum
platforms such as optical lattices~\cite{Das2024Altermagnetism}
could provide a complementary route to engineering
mirrorless hopping and exchange networks.
Spin-resolved photoemission~\cite{Zhang2025RbV2Te2O,Yang2025CrSb} and polarized inelastic neutron scattering~\cite{Liu2026SwitchableChiral} provide complementary probes of the electronic spin texture and the magnon chirality distribution.

\medskip


\prlparagraph{Note added.}%
While finalizing this manuscript, we became aware of related
work by Li \textit{et al.}~\cite{Li2026PlanarChiral}, where structural handedness
controls the \(d\)-wave harmonic mixing, with the nodal points sampled at the Fermi level set by the chemical potential.
\medskip

\prlparagraph{Acknowledgments.}%
We thank T. Saha-Dasgupta for fruitful discussions.
This research was funded by the Deutsche Forschungsgemeinschaft (DFG, German Research Foundation) – Project-ID 258499086 – SFB 1170; through the Würzburg-Dresden Cluster of Excellence on Complexity, Topology, and Dynamics in Quantum Matter (ctd.qmat) – Project-ID 390858490 – EXC 2147; and through the Research Unit QUAST – Project-ID 449872909 – FOR 5249. MD acknowledges support from the Studienstiftung des deutschen Volkes. The authors used generative AI tools from Anthropic (Claude Opus) to assist with code testing, data analysis, and manuscript editing. The authors reviewed and revised the manuscript in several stages and take full responsibility for the work.

\par

\makeatletter
\IfFileExists{reference.bib}{%
  \bibliography{reference}%
}{%

}
\makeatother

\onecolumngrid
\clearpage
\onecolumngrid

\setcounter{section}{0}
\setcounter{subsection}{0}
\setcounter{equation}{0}
\setcounter{figure}{0}
\setcounter{table}{0}
\setcounter{secnumdepth}{2}

\renewcommand{\thesection}{S\arabic{section}}
\renewcommand{\thesubsection}{\thesection.\arabic{subsection}}
\renewcommand{\theequation}{S\arabic{equation}}
\renewcommand{\thefigure}{S\arabic{figure}}
\renewcommand{\thetable}{S\arabic{table}}
\makeatletter
\renewcommand{\p@subsection}{}
\makeatother

\renewcommand{\theHsection}{supp.S\arabic{section}}
\renewcommand{\theHsubsection}{supp.S\arabic{section}.\arabic{subsection}}
\renewcommand{\theHequation}{supp.S\arabic{equation}}
\renewcommand{\theHfigure}{supp.S\arabic{figure}}
\renewcommand{\theHtable}{supp.S\arabic{table}}
\renewcommand{\theHsubfigure}{supp.S\arabic{figure}.\arabic{subfigure}}

\pdfbookmark[0]{Supplemental Material}{supplement}
\phantomsection\label{sm:start}
\begin{center}
{\large\bfseries Supplemental Material for\\[2mm]
``Electronic and magnonic nematic director in mirrorless \(C_4\) altermagnets''}\\[4mm]
Sarbajit Mazumdar, Matteo D\"urrnagel, Jonas Issing, Jannis Seufert, Tobias M\"uller,\\
Lennart Klebl, Ronny Thomale, and Michael Klett\\[2mm]
{\small\itshape Institut f\"ur Theoretische Physik und Astrophysik and
W\"urzburg-Dresden Cluster of Excellence ctd.qmat,\\
Julius-Maximilians-Universit\"at W\"urzburg, Am Hubland, Campus S\"ud,
W\"urzburg 97074, Germany}
\end{center}

\noindent Equations, figures and tables numbered without the prefix S refer to the main text.

\setcounter{tocdepth}{2}
\supplementarytableofcontents

\suppsection{Model and Bloch Hamiltonian}
\label{sec:supp-hamiltonian}

The square lattice has primitive vectors \(\hat x,\hat y\), lattice constant one, and
basis positions \(\br_A=0\), \(\br_B=(\hat x+\hat y)/2\). The four
intersublattice bonds \((\pm\hat x\pm\hat y)/2\) connect an \(A\) site to the
\(B\) sites of the cells shifted by
\(\mathcal D=\{0,-\hat x,-\hat y,-\hat x-\hat y\}\). With
\(n_{\br\alpha s}=c^\dagger_{\br\alpha s}c_{\br\alpha s}\), the Hamiltonian is
\begin{align}
\mathcal H_0={}&t'\sum_{\br,\boldsymbol D\in\mathcal D,s}
\left(c^\dagger_{\br A s}c_{\br+\boldsymbol D,Bs}+\mathrm{H.c.}\right)
\nonumber\\
&+t_{\mathrm L}\sum_{\br,s}
\left(c^\dagger_{\br A s}c_{\br+\hat x,A s}
+c^\dagger_{\br B s}c_{\br+\hat y,B s}+\mathrm{H.c.}\right)
\nonumber\\
&+t_{\mathrm{Ru}}\sum_{\br,s}
\left(c^\dagger_{\br A s}c_{\br+\hat x-\hat y,A s}
+c^\dagger_{\br B s}c_{\br+\hat x+\hat y,B s}+\mathrm{H.c.}\right)
\nonumber\\
&+\Delta\sum_{\br,s}s(n_{\br A s}-n_{\br B s})
-\mu\sum_{\br,\alpha,s}n_{\br\alpha s}.
\label{eq:supp-real-space-H}
\end{align}
The staggered exchange field \(\Delta\) is compensated within each cell and
fixes the collinear quantization axis. We set \(t'=1\). Unless stated
otherwise, \(\Delta=0.5t'\), \(t_{\mathrm L}=0.4t'\sin^2\eta\),
\(t_{\mathrm{Ru}}=0.4t'\cos^2\eta\), and \(\eta=0.2\pi\). The filling \(n\) is
the number of electrons per lattice site, \(0\le n\le2\).

Using \(c_{\br\alpha s}=N^{-1/2}\sum_{\bk}
e^{i\bk\cdot(\br+\br_\alpha)}c_{\bk\alpha s}\) gives
\begin{equation}
H_s(\bk)=
\begin{pmatrix}
\epsilon_A(\bk)-\mu+s\Delta&\gamma(\bk)\\
\gamma(\bk)&\epsilon_B(\bk)-\mu-s\Delta
\end{pmatrix},
\label{eq:supp-matrix-H}
\end{equation}
with
\begin{align}
\epsilon_A(\bk)&=2t_{\mathrm L}\cos k_x
+2t_{\mathrm{Ru}}\cos(k_x-k_y),
\label{eq:supp-epsA}\\
\epsilon_B(\bk)&=2t_{\mathrm L}\cos k_y
+2t_{\mathrm{Ru}}\cos(k_x+k_y),
\label{eq:supp-epsB}\\
\gamma(\bk)&=4t'\cos\frac{k_x}{2}\cos\frac{k_y}{2}.
\label{eq:supp-gamma}
\end{align}
This is Eq.~\eqref{eq:pauli-H} with \(d_0=(\epsilon_A+\epsilon_B)/2-\mu\),
\(d_x=\gamma\), and \(g=(\epsilon_A-\epsilon_B)/2\). All three form factors are
even in \(\bk\). The bands are
\begin{equation}
E_{\lambda s}(\bk)=d_0(\bk)+\lambda\rho_s(\bk),
\qquad
\rho_s(\bk)=\sqrt{d_x(\bk)^2+[g(\bk)+s\Delta]^2},
\qquad \lambda=\pm,
\label{eq:supp-bands}
\end{equation}
and the Fermi surfaces are the level sets \(E_{\lambda s}(\bk)=0\), since
\(d_0\) contains \(-\mu\).

\begin{figure}[t]
  \centering
  \includegraphics[width=\textwidth]{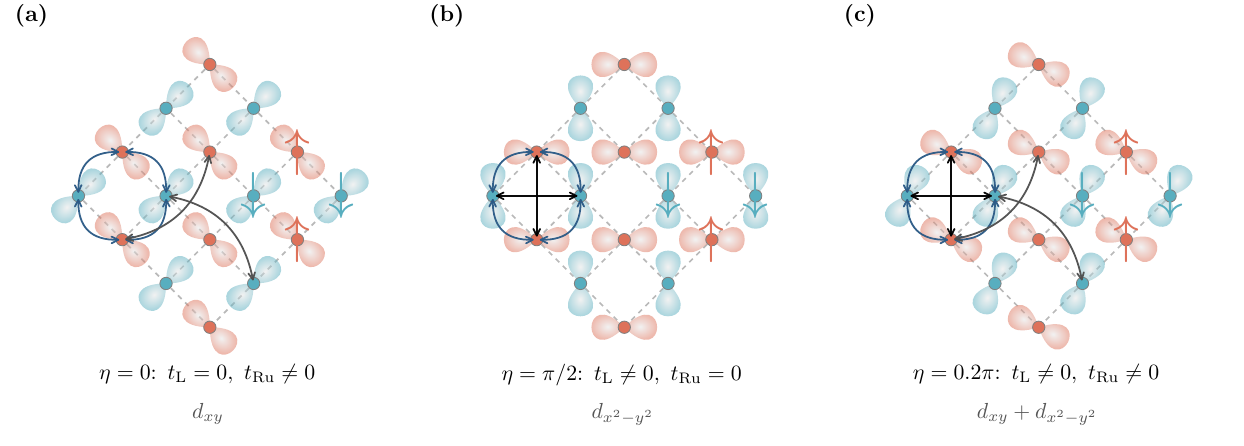}
  \caption{\textbf{Hopping geometry and harmonic content of \(g(\bk)\) versus
  \(\eta\).}
  Real-space lattice of Fig.~\ref{fig:model}(a), with the orbitals drawn at the
  respective \(\eta\) and only the hoppings that are nonzero there:
  intersublattice \(t'\) (blue), diagonal \(t_{\mathrm{Ru}}\) (grey), and
  axial \(t_{\mathrm L}\) (black). The vertical arrows indicate the opposite
  exchange fields \(\pm\Delta\) of the two sublattices.
  (a)~\(\eta=0\): \(t_{\mathrm L}=0\) and
  \(g(\bk)=2t_{\mathrm{Ru}}\sin k_x\sin k_y\) is a pure \(d_{xy}\) harmonic
  [Eq.~\eqref{eq:supp-p4g-g}]; the plane group is \(p4g\).
  (b)~\(\eta=\pi/2\): \(t_{\mathrm{Ru}}=0\) and
  \(g(\bk)=t_{\mathrm L}(\cos k_x-\cos k_y)\) is a pure \(d_{x^2-y^2}\)
  harmonic [Eq.~\eqref{eq:supp-p4m-g}]; the plane group is \(p4m\).
  (c)~\(\eta=0.2\pi\), the generic case used in Figs.~\ref{fig:model} and~\ref{fig:compass}: both hoppings are
  finite, \(g\) contains both harmonics [Eq.~\eqref{eq:form-factors-main}],
  and no mirror or glide line survives (plane group \(p4\);
  Sec.~\ref{sec:supp-symmetry}). This panel is Fig.~\ref{fig:model}(a)
  without the orbital-axis annotation.
  The parameter \(\eta\) therefore interpolates between the rutile-type
  \(d_{xy}\) and the Lieb-type \(d_{x^2-y^2}\) altermagnet at fixed
  staggered order. Parameters as in Fig.~\ref{fig:model}:
  \(t_{\mathrm L}=0.4\,t'\sin^2\eta\), \(t_{\mathrm{Ru}}=0.4\,t'\cos^2\eta\).}
  \label{fig:supp-eta-cases}
\end{figure}

Figure~\ref{fig:supp-eta-cases} shows the hopping networks at the two endpoints
and at \(\eta=0.2\pi\). The axial bonds contribute the \(d_{x^2-y^2}\) harmonic
of \(g\), the diagonal bonds the \(d_{xy}\) harmonic. Varying \(\eta\) changes
only their relative weight.

\suppsection{Exact spin-degeneracy condition}
\label{sec:supp-degeneracy}

For corresponding bands of opposite spin,
\begin{equation}
\rho_+^2(\bk)-\rho_-^2(\bk)
=[d_x^2+(g+\Delta)^2]-[d_x^2+(g-\Delta)^2]
=4\Delta g(\bk).
\label{eq:supp-spin-touch-difference}
\end{equation}
Hence, for \(\Delta\ne0\),
\begin{equation}
E_{\lambda,+}(\bk)=E_{\lambda,-}(\bk)
\quad\Longleftrightarrow\quad
g(\bk)=0.
\label{eq:supp-nodal-condition}
\end{equation}
The spin-degeneracy contours are independent of both the chemical potential and
the intersublattice hybridization \(d_x\). Varying the filling changes their
intersection with the Fermi surface and leaves the nodal texture unchanged. This
is why the nodal contours are identical in all panels of
Fig.~\ref{fig:compass}(b). A spin-degenerate point on the Fermi surface satisfies
both
\begin{equation}
g(\bk)=0
\qquad\text{and}\qquad E_{\lambda s}(\bk)=0.
\label{eq:supp-FS-touching}
\end{equation}

\suppsection{Symmetry analysis}
\label{sec:supp-symmetry}

Under the fourfold rotation \(C_4(k_x,k_y)=(-k_y,k_x)\), the form factors obey
\begin{equation}
d_0(C_4\bk)=d_0(\bk),\qquad
d_x(C_4\bk)=d_x(\bk),\qquad
g(C_4\bk)=-g(\bk).
\label{eq:supp-C4-functions}
\end{equation}
The rotation exchanges the two sublattices, which is represented by
\(U_{C_4}=\tau_x\). Since \(\tau_x\tau_z\tau_x=-\tau_z\),
\begin{equation}
U_{C_4}H_s(\bk)U_{C_4}^\dagger=H_{-s}(C_4\bk),
\qquad
E_{\lambda,-s}(C_4\bk)=E_{\lambda,s}(\bk).
\label{eq:supp-combined-C4}
\end{equation}
The spin-down bands and Fermi surfaces are thus the spin-up ones rotated by
\(\pi/2\). This combined operation, \([C_2\Vert C_{4z}]\), belongs to a spin
group~\cite{Brinkman1966,Litvin1974,Litvin1977,Liu2022SpinGroup,Xiao2024SpinGroups,Chen2024SpinGroups,Jiang2024SpinGroups};
Ref.~\cite{Le2026Catalog} classifies altermagnetic order over the magnetic
wallpaper groups, including the mirrorless square-lattice case.

For generic nonzero \(t_{\mathrm L}\) and \(t_{\mathrm{Ru}}\), an axial
reflection changes the sign of the \(d_{xy}\) harmonic, whereas a diagonal
reflection changes the sign of the \(d_{x^2-y^2}\) harmonic. Neither preserves or
reverses the complete form factor \(g(\bk)\), so no mirror or glide line
survives. The plane group is therefore \(p4\), and the combined fourfold
operation leaves the nodal orientation free. ``Mirrorless'' refers to reflections
within the plane; a horizontal mirror \(z\to-z\) leaves \(k_x\) and \(k_y\)
unchanged.

At the two endpoints, \(g\) reduces to a single harmonic,
\begin{align}
g(\bk)&=2t_{\mathrm{Ru}}\sin k_x\sin k_y
&&(\eta=0,\ p4g),
\label{eq:supp-p4g-g}\\
g(\bk)&=t_{\mathrm L}(\cos k_x-\cos k_y)
&&(\eta=\pi/2,\ p4m).
\label{eq:supp-p4m-g}
\end{align}
The sublattice-exchanging glides of \(p4g\) pin the nodes to the zone axes and the
zone boundary, and the sublattice-exchanging diagonal mirrors of \(p4m\) pin them
to \(k_x=\pm k_y\). In both cases a reflection \(M\) reverses \(g\) and preserves
\(d_0\) and \(d_x\), so that
\begin{equation}
\tau_x H_{-s}(\bk)\tau_x=H_s(M\bk),
\qquad
M=\begin{cases}
(k_x,k_y)\to(k_x,-k_y), & \eta=0,\\[2pt]
(k_x,k_y)\to(k_y,k_x), & \eta=\pi/2 .
\end{cases}
\label{eq:supp-endpoint-mirror}
\end{equation}
For every \(\eta\), Eq.~\eqref{eq:supp-C4-functions} enforces
\begin{equation}
g(\Gamma)=g(M)=0
\label{eq:supp-fixed-momenta}
\end{equation}
at the two \(C_4\)-invariant momenta, through which all nodal contours pass.

\suppsection{Closed analytic nodal contours}
\label{sec:supp-contours}

Introducing \(u=\tan(k_x/2)\) and \(v=\tan(k_y/2)\), the nodal condition
\(g(\bk)=0\) becomes
\(t_{\mathrm L}(v^2-u^2)+4t_{\mathrm{Ru}}uv=0\). For \(t_{\mathrm L}\ne0\), its
two branches are
\begin{equation}
\tan\frac{k_y}{2}=\lambda_\pm\tan\frac{k_x}{2},
\qquad
\lambda_\pm=
\frac{-2t_{\mathrm{Ru}}\pm
\sqrt{t_{\mathrm L}^2+4t_{\mathrm{Ru}}^2}}{t_{\mathrm L}}.
\label{eq:supp-nodal-branches}
\end{equation}
Since \(\lambda_+\lambda_-=-1\), the branches intersect orthogonally at
\(\Gamma\), while their orientation depends continuously on the hopping ratio.
Their periodic continuation gives the nodal contours of
Fig.~\ref{fig:compass}(b). For \(t_{\mathrm L}=0\), the nodes are the axes and
the zone boundary [Eq.~\eqref{eq:supp-p4g-g}].

\suppsection{Fermi-surface quadrupole and spin nematic director}
\label{sec:supp-quadrupole}

\suppsubsection{Definition}

For spin \(s\), band \(\lambda\), and disconnected contour \(\nu\), the Fermi
surface (FS) is the level set
\(\FS_{s\lambda\nu}=\{\bk\in\BZ:E_{\lambda s}(\bk)=0\}_\nu\), where BZ denotes the
first Brillouin zone. The contour index \(\nu\) of Eq.~\eqref{eq:Q-main} includes
\(\lambda\). We measure the polar angle
\(\theta_{\bk}=\operatorname{atan2}(k_y,k_x)\) about \(\Gamma\) in the
\(\Gamma\)-centred zone \(|k_x|,|k_y|\le\pi\) and do not normalize by the number
or length of the pockets. With its arclength weight, \(\boldsymbol{\mathcal Q}\)
depends on the Fermi-surface geometry alone. Its principal axis is the spin
nematic director.

\suppsubsection{Which angular moments survive}

The spin-resolved angular moments of the Fermi contours are
\begin{equation}
\mathcal Q^{(m)}=\sum_{s=\pm1}s\sum_{\lambda,\nu}
\oint_{\FS_{s\lambda\nu}}e^{im\theta_{\bk}}\,\dd\ell
=\sum_{s=\pm1}s\int_0^{2\pi}\mathcal L_s(\theta)\,e^{im\theta}\,\dd\theta ,
\label{eq:supp-Qell}
\end{equation}
where \(\mathcal L_s(\theta)=\sum_{\lambda,\nu}\oint_{\FS_{s\lambda\nu}}
\delta(\theta-\theta_{\bk})\,\dd\ell\) is the angular distribution of
arclength, and
\(\boldsymbol{\mathcal Q}=(\mathrm{Re}\,\mathcal Q^{(2)},\mathrm{Im}\,\mathcal Q^{(2)})\).
Two rules select the allowed moments. The bands are even in \(\bk\), so all odd
moments vanish. By Eq.~\eqref{eq:supp-combined-C4}, the spin-down contours are
the spin-up contours rotated by \(\pi/2\), which gives
\begin{equation}
\mathcal Q^{(m)}=\left(1-e^{im\pi/2}\right)
\sum_{\lambda,\nu}\oint_{\FS_{\uparrow\lambda\nu}}
e^{im\theta_{\bk}}\,\dd\ell .
\label{eq:supp-Qell-prefactor}
\end{equation}
The moments with \(m\equiv0\pmod4\) therefore cancel between the spin sectors,
and \(m=2,6,10,\dots\) remain. For the lowest one, the quadrupole, the prefactor
is \(2\): the two spin sectors add. \(\boldsymbol{\mathcal Q}\) vanishes for any
spin-degenerate Fermi surface.

The higher moments \(m=6,10,\dots\) transform under \(C_{4z}\) in the same way
as the quadrupole and can also influence the spin conductivity. A symmetric traceless
tensor in the plane has only two components, however, so all allowed moments
can enter the transport response only through one pair of amplitudes
(Sec.~\ref{sec:supp-angular}). The Fermi surface and the spin conductivity can
thus be classified in the same two-component way, although their angles need not
agree (Sec.~\ref{sec:supp-velocity-quadrupole}).

\suppsubsection{Folded angle and its conventions}

For \(|\boldsymbol{\mathcal Q}|\ne0\), the reported angle is
\begin{equation}
\varphi=\frac12\operatorname{atan2}
\!\left(|\mathcal Q_{x^2-y^2}|,|\mathcal Q_{xy}|\right)\in\left[0,\frac{\pi}{4}\right].
\label{eq:supp-phi}
\end{equation}
Three angular conventions must be distinguished. The principal axis of the
traceless tensor
\(\bigl(\begin{smallmatrix}\mathcal Q_{x^2-y^2}&\mathcal Q_{xy}\\ \mathcal Q_{xy}&-\mathcal Q_{x^2-y^2}\end{smallmatrix}\bigr)\)
with the positive eigenvalue,
\(\theta_{\mathrm{FS}}=\tfrac12\operatorname{atan2}(\mathcal Q_{xy},\mathcal Q_{x^2-y^2})\),
is defined modulo \(\pi\). The pair of principal axes is defined modulo
\(\pi/2\). The folded angle \(\varphi\) is the distance of these axes from the
nearest crystal diagonal, or equivalently of the nodal axes
\(\theta_{\mathrm{FS}}\pm\pi/4\) from the nearest crystal axis. It measures the
relative magnitude of the two components and discards their signs, so it does
not resolve the sense of a rotation.

The angle is undefined where \(\boldsymbol{\mathcal Q}\) vanishes and sensitive to
small contour changes nearby; \(|\boldsymbol{\mathcal Q}|\) should therefore be
inspected alongside \(\varphi\). It also depends on the reciprocal cell, because
\(\theta_{\bk}\) is not periodic under reciprocal-lattice translations. In the
\(\Gamma\)-centred cell used throughout, pockets centred away from \(\Gamma\)
enter at nearly fixed polar angles. The class bounds \(0.06\pi\) and
\(0.19\pi\) lie symmetrically about \(\pi/8\) and correspond to
\(|\mathcal Q_{x^2-y^2}|/|\mathcal Q_{xy}|\simeq0.4\) and \(2.5\). They serve as a
visual classification and are not phase boundaries.

\suppsubsection{Exact pinning at the symmetry endpoints}

At the endpoints, the reflection \(M\) of Eq.~\eqref{eq:supp-endpoint-mirror}
maps the spin-up contours onto the spin-down ones and preserves arclength. At
\(\eta=0\) it sends \(\theta_{\bk}\to-\theta_{\bk}\), so the \(\cos2\theta_{\bk}\)
contributions of the two spins cancel. At \(\eta=\pi/2\) it sends
\(\theta_{\bk}\to\pi/2-\theta_{\bk}\), and the \(\sin2\theta_{\bk}\) contributions
cancel. Hence
\begin{equation}
\mathcal Q_{x^2-y^2}\big|_{\eta=0}=0\ \Rightarrow\ \varphi=0,
\qquad
\mathcal Q_{xy}\big|_{\eta=\pi/2}=0\ \Rightarrow\ \varphi=\frac{\pi}{4},
\label{eq:supp-pin}
\end{equation}
at every filling for which the quadrupole is nonzero, independently of the
Fermi-surface topology.

\suppsubsection{Small-pocket limit}

Both bands have their extrema at \(\Gamma\). For a small pocket at either band
edge, \(d_0\) and \(d_x\) are isotropic to second order in \(k=|\bk|\), whereas
\begin{equation}
g(\bk)\simeq k^2\left[-\tfrac12t_{\mathrm L}\cos2\theta_{\bk}
+t_{\mathrm{Ru}}\sin2\theta_{\bk}\right].
\label{eq:supp-g-pocket}
\end{equation}
To first order in \(g\), the Fermi radius of spin \(s\) is
\(k_s(\theta)=k_F+s\,\delta(\theta)\), where \(\delta(\theta)\propto g\) with a
spin-independent prefactor. With \(\dd\ell\simeq k_s\,\dd\theta\),
Eq.~\eqref{eq:Q-main} gives
\(\boldsymbol{\mathcal Q}\propto(-\tfrac12t_{\mathrm L},t_{\mathrm{Ru}})\) and
\begin{equation}
\tan2\varphi_0=\frac{t_{\mathrm L}}{2t_{\mathrm{Ru}}} ,
\label{eq:phi-pocket}
\end{equation}
independently of \(\Delta\), \(t'\), and the pocket size, up to corrections of
relative order \(k_F^2\). For \(\eta=0.2\pi\), \(\varphi_0=0.041\pi\). The axial
harmonic enters small pockets with half the weight of the diagonal one. The
strongly \(d_{x^2-y^2}\)-like regimes of Fig.~\ref{fig:compass} therefore require
contours that extend to the zone boundary.

\suppsubsection{Dependence on the hopping interpolation}
\label{sec:supp-phi-map}

Figure~\ref{fig:supp-phi-map} shows that the filling-driven reorientation
persists over a finite range of hopping ratios. Near the band edges, the
director approaches the small-pocket limit of Eq.~\eqref{eq:phi-pocket}. At
intermediate fillings, the evolving Fermi contours redistribute weight between
the two harmonics. For \(0.05\pi\lesssim\eta\lesssim0.25\pi\), the filling alone
carries the director through all three classes, although the diagonal hopping is at least
as strong as the axial one throughout this interval. As either symmetry endpoint is
approached, the corresponding harmonic dominates over an increasingly large
filling range.

\begin{figure}[t]
  \centering
  \includegraphics[width=0.55\textwidth]{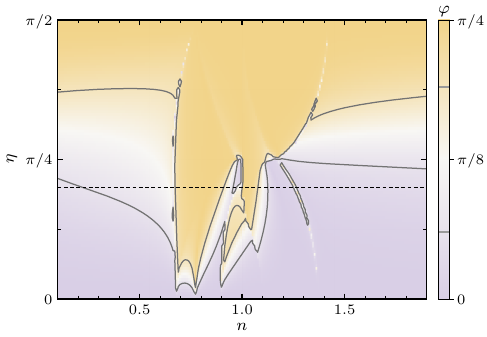}
  \caption{\textbf{Quadrupolar angle over the full hopping interpolation.}
  \(\varphi\) [Eq.~\eqref{eq:supp-phi}] as a function of filling \(n\) and of the
  interpolation parameter \(\eta\), with \(t_{\mathrm L}=0.4\,t'\sin^2\eta\) and
  \(t_{\mathrm{Ru}}=0.4\,t'\cos^2\eta\): \(\eta=0\) is the rutile-type
  (\(d_{xy}\)) and \(\eta=\pi/2\) the Lieb-type (\(d_{x^2-y^2}\)) limit. Other
  parameters and the contour extraction as in Fig.~\ref{fig:compass}. Grey
  lines: class bounds \(\varphi=0.06\pi\) and \(0.19\pi\), drawn where resolved
  by the filling grid. Dashed line: \(\eta=0.2\pi\), the cut of
  Fig.~\ref{fig:compass}(a). At \(\eta=0\) and \(\pi/2\) the angle is pinned to
  \(0\) and \(\pi/4\) at every filling.}
  \label{fig:supp-phi-map}
\end{figure}

\suppsection{Fermi-surface reconstruction diagnostics}
\label{sec:supp-lifshitz}

A Lifshitz transition changes the connectivity of the Fermi contours: a pocket
appears or disappears, a neck opens or closes, or contours
reconnect~\cite{Lifshitz1960,Blanter1994,Varlamov2021}.
Figure~\ref{fig:supp-snapshots} follows the evolution from central pockets to
boundary-crossing sheets and disconnected boundary pockets, followed by the
reappearance of central pockets at higher filling. These reconstructions
redistribute the angular weight of the Fermi contours and can produce rapid
changes of \(\varphi\). Rapid variations can also arise from a sign change of a
quadrupole component or from a small quadrupole magnitude. Identifying a Lifshitz
transition therefore requires the connectivity of the Fermi contours alongside
the director angle.

\begin{figure}[t]
  \centering
  \begin{minipage}[c]{0.47\textwidth}
    \stackinset{l}{0pt}{t}{0pt}{\small\textbf{(a)}}{%
      \raisebox{\depth}{\parbox[c][1.077\linewidth][c]{\linewidth}{\includegraphics[width=\linewidth]{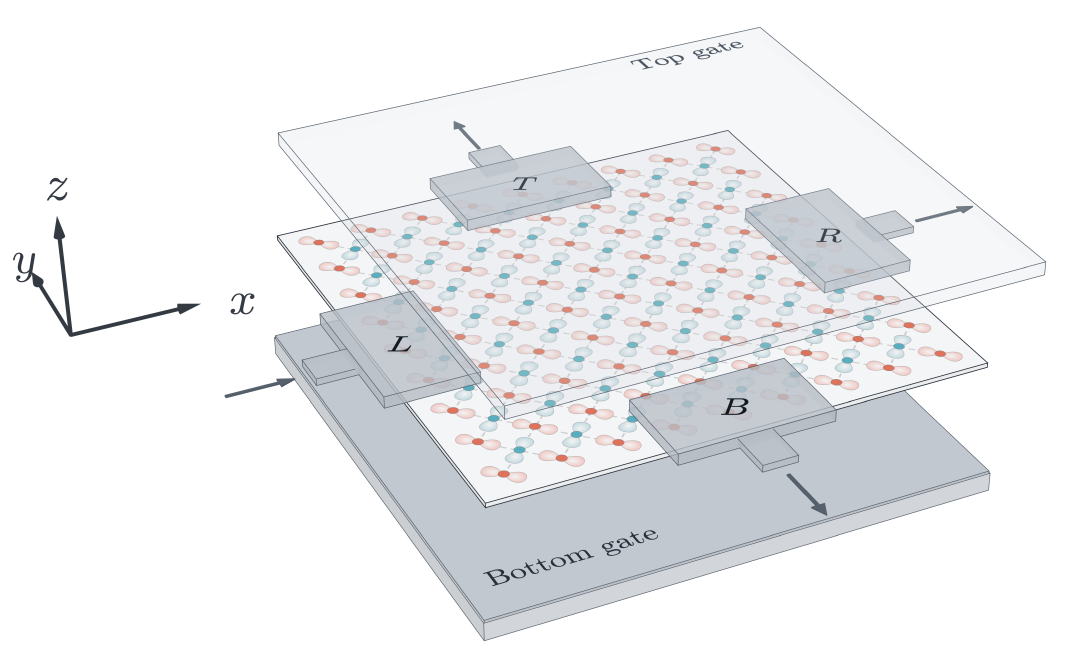}}}}
  \end{minipage}\hfill
  \begin{minipage}[c]{0.51\textwidth}
    \stackinset{l}{0pt}{t}{0pt}{\small\textbf{(b)}}{%
      \includegraphics[width=\linewidth]{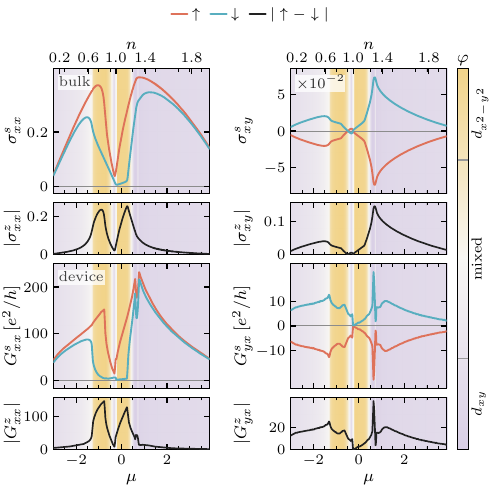}}
  \end{minipage}
  \caption{\textbf{Bulk and finite-device spin-channel transport}.
  (a)~Four-terminal device: \(440\times440\) unit cells of the model of Fig.~\ref{fig:model} with semi-infinite leads
  \(L\), \(R\), \(T\), \(B\) of width \(W=331\) unit cells, centred on the edges. Carriers are injected from \(L\); the
  gates tune \(\mu\).
  (b)~Versus \(\mu\) at \(\eta=0.2\pi\): spin-resolved bulk Drude conductivities \(\sigma^s_{xx}\), \(\sigma^s_{xy}\) (upper
  rows) and device conductances \(G^s_{xx}\), \(G^s_{yx}\) of Eqs.~\eqref{eq:supp-Gxx} and \eqref{eq:supp-Gyx} (lower rows) for
  spin up (orange) and spin down (cyan), with the magnitude of their difference (black). Background: \(\varphi(\mu)\) on the
  colour scale of Fig.~\ref{fig:compass}; top axis: filling \(n\). Units in Sec.~\ref{sec:supp-kubo}.}
  \label{fig:transport}
\end{figure}

The sharpest transport feature, the transverse spin contrast near
\(n\simeq1.2\)--\(1.3\) in Fig.~\ref{fig:transport}(b), lies between two
reconstructions of the upper band. At \(\mu\simeq0.61t'\), necks open at saddle
points of generic momentum. At
\(\mu=2(t_{\mathrm{Ru}}-t_{\mathrm L})+\Delta\simeq0.75t'\), the contours reconnect
through the spin-degenerate saddle point at \(M\).

\begin{figure*}[t]
  \centering
  \includegraphics[width=\textwidth]{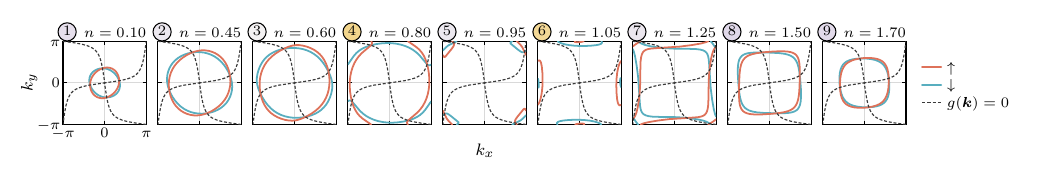}
  \caption{\textbf{Complete Fermi-surface sequence of Fig.~\ref{fig:compass}.}
  Spin-resolved Fermi surfaces (orange: spin up; cyan: spin down) at the
  fillings \(n=0.10\), \(0.45\), \(0.60\), \(0.80\), \(0.95\), \(1.05\), \(1.25\), \(1.50\), \(1.70\) and nodal contours
  \(g(\bk)=0\) (dashed), \(\eta=0.2\pi\), other parameters as in
  Fig.~\ref{fig:model}; discs coloured by \(\varphi\). Panels \encircled{1}, \encircled{4}, \encircled{5}, \encircled{9} are
  panels \encircled{1} to \encircled{4} of Fig.~\ref{fig:compass}(b).}
  \label{fig:supp-snapshots}
\end{figure*}



\suppsection{Spin-projected Kubo formalism}
\label{sec:supp-kubo}

\begin{figure*}[t]
  \centering
  \subfloat[\(\eta=0\)]{%
    \includegraphics[width=0.49\textwidth]{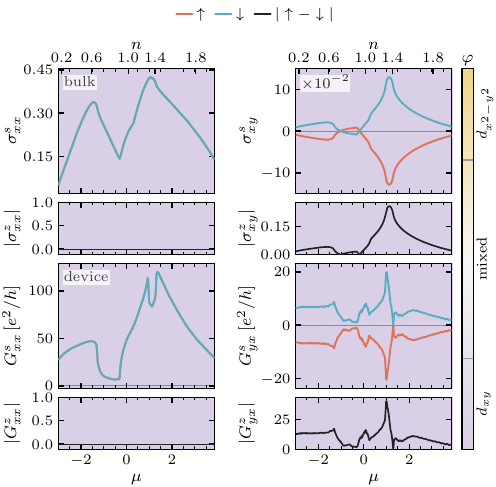}}
  \hfill
  \subfloat[\(\eta=\pi/2\)]{%
    \includegraphics[width=0.49\textwidth]{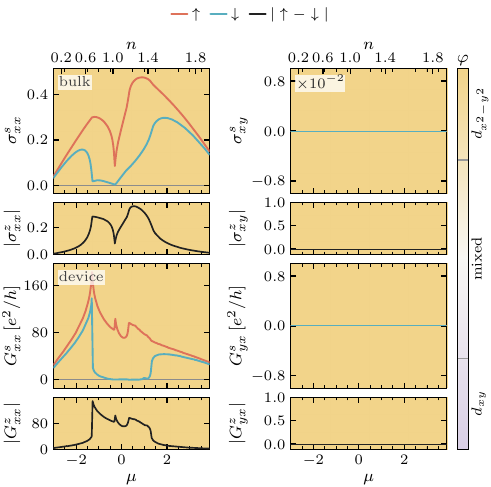}}
  \caption{\textbf{Symmetry limits of bulk and finite-device transport} at
  (a) \(\eta=0\) and (b) \(\eta=\pi/2\). Upper panels: bulk conductivities
  \(\sigma_{xx}^s\) and \(\sigma_{xy}^s=\sigma_{yx}^s\); lower panels: conductances
  \(G_{xx}^s\) and \(G_{yx}^s\) of a device with \(280\times280\) unit cells and lead width \(W=211\),
  in (a) averaged over the two edge terminations. The longitudinal spin contrast vanishes at
  \(\eta=0\), the transverse response at \(\eta=\pi/2\). Curves, colours, and units as in
  Fig.~\ref{fig:transport}(b); the background is uniform because \(\varphi\)
  is pinned to \(0\) and \(\pi/4\), respectively.}
  \label{fig:supp-kwant-limits}
\end{figure*}

Since \(s_z\) is conserved, the two spin sectors contribute independently to the
conductivity. In the low-temperature intraband limit of the Kubo--Greenwood
formalism~\cite{Kubo1957,Greenwood1958,Calderin2017,Huhtinen2023}, with a common
relaxation time \(\tau\),
\begin{equation}
\sigma_{ij}^s=e^2\tau\sum_{\lambda=\pm}
\int_\BZ\frac{\dd^2k}{(2\pi)^2}
v_{i,s}^{(\lambda)}v_{j,s}^{(\lambda)}
\delta(E_{\lambda s}) ,
\label{eq:supp-drude}
\end{equation}
where \(v_{i,s}^{(\lambda)}=\hbar^{-1}\partial_{k_i}E_{\lambda s}\) follows from
Eq.~\eqref{eq:supp-bands}. The charge and spin conductivities are
\begin{equation}
\boldsymbol\sigma^c=\boldsymbol\sigma^\uparrow+
\boldsymbol\sigma^\downarrow,
\qquad
\boldsymbol\sigma^z=\boldsymbol\sigma^\uparrow-
\boldsymbol\sigma^\downarrow .
\label{eq:supp-charge-spin}
\end{equation}
\(\boldsymbol\sigma^z\) is a contrast between spin-resolved charge
conductivities. The corresponding angular-momentum current response differs from
it by the factor \(-\hbar/(2e)\), with \(e>0\) and a sign that depends on the
current convention; this factor is not applied to the plotted data. Since all
conductivities are proportional to \(\tau\), we compare only their relative
magnitudes. In Figs.~\ref{fig:transport}(b) and~\ref{fig:supp-kwant-limits},
conductivities are in units of \(e^2\tau t'/\hbar^2\), with the lattice constant
set to one, and device conductances in units of \(e^2/h\).

\suppsection{Angular decomposition of the transport response}
\label{sec:supp-angular}

For an electric field along \(\bn=(\cos\theta_E,\sin\theta_E)\), the longitudinal
and transverse responses are
\(\sigma^z_\parallel=\bn^{\mathsf T}\boldsymbol\sigma^z\bn\) and
\(\sigma^z_\perp=\bmvec^{\mathsf T}\boldsymbol\sigma^z\bn\) with
\(\bmvec=(-\sin\theta_E,\cos\theta_E)\). Since \(\boldsymbol\sigma^z\) is symmetric
and traceless (Sec.~\ref{sec:supp-conductivity-symmetry}),
\begin{equation}
\begin{aligned}
\sigma_\parallel^z(\theta_E)&=
\mathcal C_{x^2-y^2}\cos2\theta_E+\mathcal C_{xy}\sin2\theta_E,\\
\sigma_\perp^z(\theta_E)&=
\mathcal C_{xy}\cos2\theta_E-\mathcal C_{x^2-y^2}\sin2\theta_E,
\end{aligned}
\qquad
\mathcal C_{x^2-y^2}=\frac{\sigma_{xx}^z-\sigma_{yy}^z}{2},
\quad
\mathcal C_{xy}=\sigma_{xy}^z .
\label{eq:supp-angular-transport}
\end{equation}
For a field along \(\hat x\), the two amplitudes are the longitudinal and the
transverse (spin-splitter) responses of the main text. The pairs
\((\mathcal C_{x^2-y^2},\mathcal C_{xy})\) and
\((\mathcal Q_{x^2-y^2},\mathcal Q_{xy})\) transform identically under rotations of
the reference axes, as the \(\cos2\theta\) and \(\sin2\theta\) components of a
traceless quadrupole. This correspondence is one of symmetry, not of numerical
equality.

\suppsection{Transport angle from the velocity-weighted quadrupole}
\label{sec:supp-velocity-quadrupole}

With \(\dd^2k\,\delta(E)\to\dd\ell/(\hbar|\mathbf v|)\),
Eq.~\eqref{eq:supp-drude} becomes an integral over the Fermi contours. Let
\(\theta_{\mathbf v}=\operatorname{atan2}(v_y,v_x)\) be the local direction of the
Fermi velocity. The traceless part of \(v_iv_j\) then gives the exact relation
\begin{equation}
\left(\mathcal C_{x^2-y^2},\mathcal C_{xy}\right)=\frac{e^2\tau}{8\pi^2\hbar}\,\boldsymbol{\mathcal Q}_v,
\qquad
\boldsymbol{\mathcal Q}_v=\sum_{s=\pm1}s\sum_\nu\oint_{\FS_{s\nu}}|\mathbf v|
\begin{pmatrix}\cos2\theta_{\mathbf v}\\ \sin2\theta_{\mathbf v}\end{pmatrix}\dd\ell .
\label{eq:supp-Qv-identity}
\end{equation}
The spin conductivity is thus the velocity-weighted quadrupole of the
spin-resolved Fermi surfaces. Compared with Eq.~\eqref{eq:Q-main}, the velocity
direction replaces the polar angle \(\theta_{\bk}\), and \(|\mathbf v|\,\dd\ell\)
replaces the arclength.

\begin{figure}[t]
  \centering
  \includegraphics[width=0.55\textwidth]{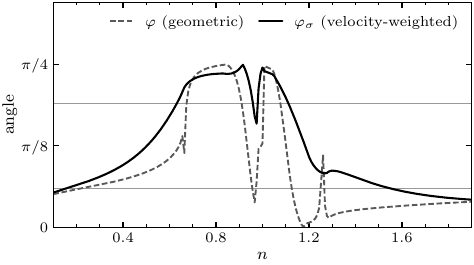}
  \caption{\textbf{Conductivity angle versus geometric angle at
  \(\eta=0.2\pi\).}
  Folded angle \(\varphi_\sigma\) of the Drude spin-conductivity tensor,
  Eq.~\eqref{eq:supp-phi-sigma}, obtained from the velocity-weighted
  Fermi-surface quadrupole \(\boldsymbol{\mathcal Q}_v\) (solid), and the geometric angle
  \(\varphi\) of Fig.~\ref{fig:compass} (dashed). For a field along \(\hat x\),
  the longitudinal spin contrast \(|\sigma^z_{xx}|\) exceeds the transverse one
  \(|\sigma^z_{xy}|\) where \(\varphi_\sigma>\pi/8\). Grey lines mark the class
  thresholds \(0.06\pi\) and \(0.19\pi\) of the main text.}
  \label{fig:supp-transport-angle}
\end{figure}

The principal axis
\(\theta_\sigma=\tfrac12\operatorname{atan2}(\mathcal C_{xy},\mathcal C_{x^2-y^2})\),
defined modulo \(\pi\), is the transport counterpart of \(\theta_{\mathrm{FS}}\)
(Sec.~\ref{sec:supp-quadrupole}). The spin contrast is purely longitudinal for a
field along \(\theta_\sigma\) or \(\theta_\sigma+\pi/2\) and purely transverse
along \(\theta_\sigma\pm\pi/4\). For a field along a crystal axis, the folded angle
\begin{equation}
\varphi_\sigma=\frac12\operatorname{atan2}
\!\left(|\mathcal C_{x^2-y^2}|,|\mathcal C_{xy}|\right),
\qquad
\tan2\varphi_\sigma=\frac{|\sigma^z_{xx}|}{|\sigma^z_{xy}|},
\label{eq:supp-phi-sigma}
\end{equation}
measures the partition between the two channels. The longitudinal contrast
dominates for \(\varphi_\sigma>\pi/8\), the transverse one for
\(\varphi_\sigma<\pi/8\). The relaxation time cancels in \(\varphi_\sigma\). Because
\(\theta_{\mathbf v}\) is a local property of the contour, \(\varphi_\sigma\),
unlike \(\varphi\), does not depend on the choice of reciprocal cell. The geometric and transport quadrupoles probe the same Fermi contours with
different weights. The former measures their angular distribution about
\(\Gamma\), whereas the latter resolves the velocity directions and weights them
by the group speed. Their directors therefore follow the same broad
redistribution with filling but can differ quantitatively and even belong to
different classes [Fig.~\ref{fig:supp-transport-angle}]. Near both band edges the
two angles approach the common value \(\varphi_0\) of Eq.~\eqref{eq:phi-pocket},
because the inverse-mass tensor of a small pocket inherits the anisotropy of
\(g\). They differ most where the contours break into boundary pockets and
reconnect (Sec.~\ref{sec:supp-lifshitz}).

At \(n=0.95\) [panel \encircled{3} of Fig.~\ref{fig:compass}(b)], each spin sector has a
single pocket centred at \(M\). Viewed from \(\Gamma\), these contours lie near the
diagonals, whereas their velocities favour the crystal axes. Consequently,
\(\varphi\approx0.08\pi\) is mixed, while \(\varphi_\sigma\approx0.21\pi\) is
\(d_{x^2-y^2}\)-like.


\suppsection{Fourfold constraints on the conductivity tensor}
\label{sec:supp-conductivity-symmetry}

Differentiating Eq.~\eqref{eq:supp-combined-C4} with respect to \(k_i\) gives the
transformation of the velocity operators
\(\hat v_{i,s}=\hbar^{-1}\partial_{k_i}H_s\),
\begin{equation}
U_{C_4}\hat v_{i,s}(\bk)U_{C_4}^\dagger
=\sum_j(R_{\pi/2})_{ji}\hat v_{j,-s}(R_{\pi/2}\bk),
\qquad
R_{\pi/2}=\begin{pmatrix}0&-1\\1&0\end{pmatrix}.
\label{eq:supp-velocity-operator-transform}
\end{equation}
The band energies of the two spins are related by the same rotation, so the
Drude tensors of Eq.~\eqref{eq:supp-drude} obey
\begin{equation}
\boldsymbol\sigma^\downarrow
=R_{\pi/2}\boldsymbol\sigma^\uparrow R_{\pi/2}^{\mathsf T}.
\label{eq:supp-conductivity-C4}
\end{equation}
For the symmetric tensor
\(\boldsymbol\sigma^\uparrow=\bigl(\begin{smallmatrix}a&b\\b&c\end{smallmatrix}\bigr)\),
this yields
\begin{equation}
\boldsymbol\sigma^c=(a+c)\,\openone,
\qquad
\boldsymbol\sigma^z=
\begin{pmatrix}a-c&2b\\2b&c-a\end{pmatrix}.
\label{eq:supp-sigma-difference}
\end{equation}
The charge conductivity is isotropic, and the spin conductivity is symmetric and
traceless. The redistribution discussed in the main text is therefore confined to
the spin channel. Its transverse part, \(\sigma^z_{xy}=\sigma^z_{yx}\), is a
spin-splitter response, not an antisymmetric Hall response. At \(\eta=0\), the sublattice-preserving diagonal mirror of \(p4g\) exchanges
\(x\) and \(y\) within each spin block, so \(a=c\). At \(\eta=\pi/2\), the
sublattice-preserving axial mirrors of \(p4m\) impose \(b=0\). For a field along a
crystal axis, the spin contrast is thus purely transverse at \(\eta=0\) and purely
longitudinal at \(\eta=\pi/2\) [Fig.~\ref{fig:supp-kwant-limits}], in line with the
pinning of \(\varphi\) in Eq.~\eqref{eq:supp-pin}.

\emph{Other rank-two responses.} The argument uses only that (i)~\(S^z\) is conserved, so the response separates into
spin blocks; (ii)~\([C_2\Vert C_{4z}]\) exchanges these blocks; and (iii)~the response is a real symmetric in-plane tensor
built from a \(\bk\) sum of products of two vector matrix elements that transform as the velocities,
Eq.~\eqref{eq:supp-velocity-operator-transform}, multiplied by scalars that depend only on band energies. For any such
tensor, the spin sum is isotropic, the spin difference is traceless and transforms as
\((\mathcal Q_{x^2-y^2},\mathcal Q_{xy})\), and a sublattice-exchanging vertical mirror or glide pins its orientation.
Examples are the optical generation-rate tensor of \(\alpha\)-MnO\(_2\) (Sec.~\ref{sec:supp-optical}) and the
chirality-resolved magnon spin-current kernel (Sec.~\ref{sec:supp-magnon}), where the chirality plays the role of \(s\).
Without such a mirror, different responses of the same material need not share the same angle, because each weights the
states differently.

\suppsection{Four-terminal Kwant calculation}
\label{sec:supp-kwant}

The four-terminal device of Fig.~\ref{fig:transport}(a) tests whether the redistribution of the bulk spin conductivity
survives in a finite ballistic conductor with contacts and boundaries. Device and leads share the Hamiltonian of
Eq.~\eqref{eq:supp-real-space-H}. Kwant~\cite{Groth2014Kwant} treats the conserved spin sectors separately and yields the
transmission from lead \(p\) into lead \(q\) from the scattering matrix~\cite{Landauer1957,Buttiker1986},
\begin{equation}
T^s_{q\leftarrow p}(E)=
\Tr[S^s_{qp}(E)^\dagger S^s_{qp}(E)] ;
\label{eq:supp-transmission}
\end{equation}
equivalent Green-function formulations are given in
Refs.~\cite{Caroli1971,Fisher1981,Khomyakov2005,LopezSancho1985,PhysRevE.86.011141}. For injection from the left lead
\(L\), the longitudinal and transverse conductances are
\begin{align}
G_{xx}^s&=\frac{e^2}{h}T^s_{R\leftarrow L},
\label{eq:supp-Gxx}\\
G_{yx}^s&=\frac{e^2}{2h}
\left(T^s_{T\leftarrow L}-T^s_{B\leftarrow L}\right),
\label{eq:supp-Gyx}
\end{align}
where \(R\), \(T\), and \(B\) denote the right, top, and bottom leads. We define the spin conductance contrast as
\(G^z_{ij}=G^\uparrow_{ij}-G^\downarrow_{ij}\). \(G^s_{yx}\) is an exit imbalance, not a
floating-probe Hall response with \(I_T=I_B=0\). As the chemical potential varies, the available propagating modes and their velocity distribution change, while the
magnetic order and the device orientation remain fixed. The conductances reproduce the broad redistribution of the bulk
spin contrast between the longitudinal and transverse channels [Fig.~\ref{fig:transport}(b)]. The longitudinal contrast
dominates where the Fermi surface is \(d_{x^2-y^2}\)-like, the transverse one at high filling, where it is
\(d_{xy}\)-like. Conductivity and conductance differ in detail, because the former weights velocities with the relaxation
time and the latter counts transmitted modes.

\paragraph*{Symmetry and boundary termination.}
At \(\eta=\pi/2\), the mirror \(y\to-y\) preserves the spin and exchanges \(T\) and \(B\), so \(G^s_{yx}=0\)
[Fig.~\ref{fig:supp-kwant-limits}(b)]. At \(\eta=0\), the sublattice-exchanging glide of \(p4g\) enforces
\(\sigma^z_{xx}=0\) in the bulk. Its fractional translation is incompatible with a single finite termination but relates
two complementary ones with exchanged spin sectors. Averaging over both restores \(G^z_{xx}=0\)
[Fig.~\ref{fig:supp-kwant-limits}(a)].

\paragraph*{Numerical implementation.}
Transmissions are evaluated at the Fermi energy \(E=0\),
with the chemical potential \(\mu\) entering both the
device and lead Hamiltonians.
The bulk conductivities are evaluated on a
\(901\times901\) momentum mesh using a Lorentzian
broadening of half-width \(0.01\,t'\).

\begin{figure}[t]
  \centering
  \includegraphics[width=0.62\textwidth]{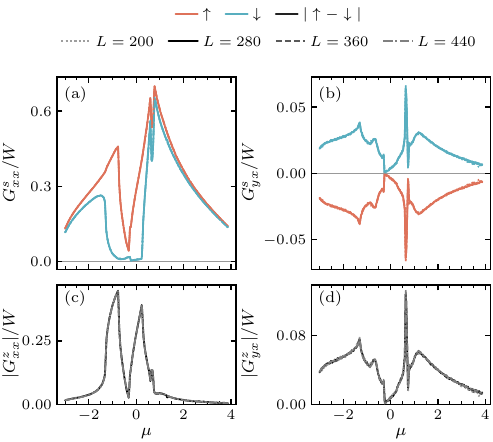}
  \caption{\textbf{Finite-size dependence of the device response at \(\eta=0.2\pi\).}
  Spin-resolved (a) longitudinal and (b) transverse conductances and
  (c,d) the magnitudes of their spin contrasts, per lead row, for square devices of side
  \(L=200\), \(280\), \(360\), and \(440\) unit cells with lead widths
  \(W=151\), \(211\), \(271\), and \(331\).}
  \label{fig:supp-size}
\end{figure}

\paragraph*{Finite-size dependence.}
In the ballistic regime, the number of propagating channels scales approximately with the contact width \(W\). The
conductances per lead row, \(G/W\), nearly coincide for all four device sizes [Fig.~\ref{fig:supp-size}]. The
redistribution thus persists across the sizes considered.

\suppsection{Correlated slave-boson formalism}
\label{sec:supp-sb}

\begin{figure*}[t]
  \centering
  \includegraphics[width=\textwidth]{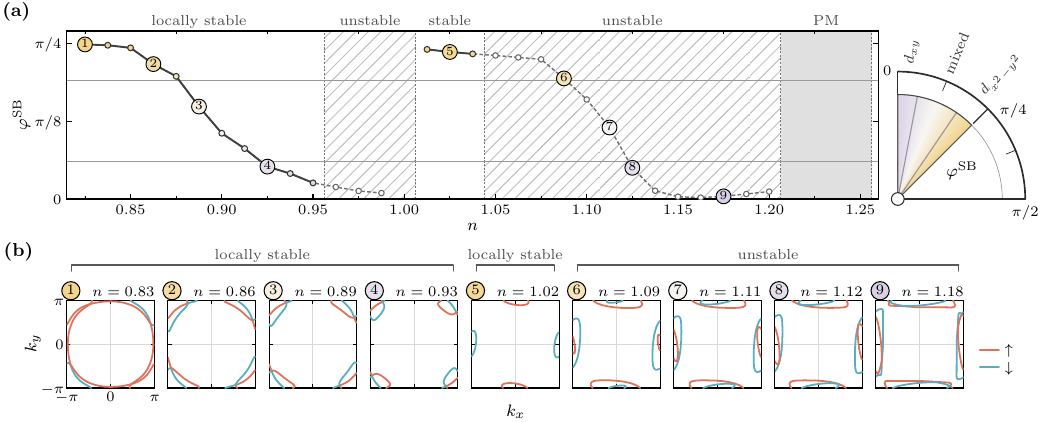}
  \caption{\textbf{Slave-boson spin nematic director and stability.}
  (a)~Folded quasiparticle angle \(\varphi^{\mathrm{SB}}\) versus filling for
  the interacting two-sublattice model at \(U=6\) and \(V=1.5\), with the
  hoppings of Fig.~\ref{fig:model} and no staggered field (\(\Delta=0\)); colour scale and
  class thresholds as in Fig.~\ref{fig:compass}. Filled symbols on solid
  lines mark saddles that are locally stable along \(\Gamma\)--\(X\)--\(M\)--\(\Gamma\),
  \(0.825\lesssim n\lesssim0.95\) and \(1.01\lesssim n\lesssim1.04\). Open symbols on dashed lines, over the hatched
  regions, are converged solutions with a negative Gaussian mode (unstable
  continuation); the half-filled point itself was not computed. For
  \(n\gtrsim1.21\) only the paramagnetic (PM) saddle is found (grey). The
  numbered discs mark the fillings of panels \encircled{1} to \encircled{9} in (b). Right: the director dial of Fig.~\ref{fig:compass} for \(\varphi^{\mathrm{SB}}\).
  (b)~Spin-resolved quasiparticle Fermi surfaces (orange: spin up; cyan: spin
  down) at the marked fillings, grouped by stability; the disc with the panel
  number is coloured by \(\varphi^{\mathrm{SB}}\). Only the stable portion is used
  to establish the survival of the filling-dependent quasiparticle quadrupole.}
  \label{fig:supp-sb}
\end{figure*}

To test whether the reorientation survives when the altermagnetic order arises spontaneously, we set \(\Delta=0\) in
\(\mathcal H_0\) [Eq.~\eqref{eq:supp-real-space-H}] and add local and intersite repulsions,
\begin{equation}
\mathcal H=\mathcal H_0
+U\sum_{\br,\alpha=A,B}n_{\br\alpha\uparrow}n_{\br\alpha\downarrow}
+V\sum_{\br}\left(n_{\br A}n_{\br+\hat x,A}+n_{\br B}n_{\br+\hat y,B}\right),
\label{eq:supp-interacting-H}
\end{equation}
with \(n_{\br\alpha}=\sum_sn_{\br\alpha s}\). The compensated sublattice moments then develop at the saddle point.
Figure~\ref{fig:supp-sb} uses \(U=6t'\) and \(V=1.5t'\). The onsite interaction is treated within the spin-rotationally invariant Kotliar--Ruckenstein slave-boson (SB)
formalism~\cite{Kotliar1986,Li1989,Fresard1992,Lechermann2007}. The intersite repulsion \(V\) acts on the axial
same-sublattice bonds and is included at the Hartree level. For equal densities on the two sublattices it contributes
\(2Vn^2\) per unit cell at fixed filling and leaves the saddle point unchanged. It nevertheless enters the charge sector
of the Gaussian fluctuation matrix (Sec.~\ref{sec:supp-stability}) through the form factors \(2V\cos q_x\) on \(A\) and
\(2V\cos q_y\) on \(B\).

In this representation, the electron operators are \(c_{i\alpha}=\hat z_{i\alpha}f_{i\alpha}\), where \(f_{i\alpha}\) is a
pseudofermion spinor and \(i\) labels the unit cells. The matrix \(\hat z_{i\alpha}\) is built from bosons for empty and
doubly occupied sites and from a scalar and a vector boson for singly occupied sites. Lagrange multipliers enforce the
local completeness relation and equate the pseudofermion and bosonic charge and spin
densities~\cite{Fresard2012,Lee2021SlaveBoson}. At the static saddle point, the quasiparticles obey
\begin{equation}
\mathcal H_f^{\mathrm{SB}}=
\sum_{ij,\alpha\beta}f_{i\alpha}^\dagger
\hat z_{i\alpha}^\dagger\hat t_{i\alpha,j\beta}
\hat z_{j\beta}f_{j\beta}
+\mathcal H_{\mathrm{loc}}^{\mathrm{SB}}
+\mathcal H_{\mathrm{constr}} ,
\label{eq:supp-SB-Hf}
\end{equation}
with the bare hopping matrices \(\hat t_{i\alpha,j\beta}\), the local boson energies
\(\mathcal H_{\mathrm{loc}}^{\mathrm{SB}}\), and the constraint terms \(\mathcal H_{\mathrm{constr}}\). The free energy is
stationary with respect to all boson amplitudes and multipliers, which may differ between the sublattices and thus permit
a compensated collinear solution. The quasiparticle Fermi contours are obtained from this renormalized Hamiltonian and
analyzed using the same geometric quadrupole as in Sec.~\ref{sec:supp-quadrupole}. This allows a direct comparison with
the noninteracting director.

\suppsection{Gaussian stability analysis}
\label{sec:supp-stability}

To test whether a saddle point is locally stable, we expand the effective action to second order in the fluctuations
\(\delta\psi_a(q)\) of the boson and multiplier fields, with \(q\equiv(\bq,i\omega_n)\),
\begin{equation}
S_{\mathrm{eff}}\simeq S_{\mathrm{sp}}
+\frac12\sum_{q,ab}\delta\psi_a(-q)\,
\mathcal M_{ab}(q)\,\delta\psi_b(q),
\qquad
\mathcal M_{ab}(q)=
\left.\frac{\delta^2S_{\mathrm{eff}}}
{\delta\psi_a(-q)\,\delta\psi_b(q)}
\right|_{\mathrm{sp}} ,
\label{eq:supp-Gaussian-action}
\end{equation}
where sp denotes the saddle point and \(a,b\) run over the fields of both
sublattices~\cite{Riegler2020,Seufert2021,Riegler2023,Klett2024,Mazumdar2026SB}. The action is stationary but
not minimal along the multiplier directions, so the static matrix \(\mathcal M(\bq,0)\) has one negative eigenvalue per
multiplier field by construction. Any additional negative eigenvalue signals a physical instability, that is, a
fluctuation that lowers the free energy. Since \(S^z\) is conserved, each instability belongs either to the neutral
sector, in which charge and longitudinal-spin fluctuations are coupled, or to the transverse-spin sector. We evaluate this criterion at \(\bq\neq0\) along \(\Gamma\)--\(X\)--\(M\)--\(\Gamma\), with \(256\times256\) momenta in the
fluctuation integrals; all stability statements refer to this path. At \(\bq=0\), the two transverse Goldstone modes have
zero eigenvalue.

For \(U=6t'\) and \(V=1.5t'\), the collinear saddle point is locally stable along the tested momentum path for
\(0.825\lesssim n\lesssim0.95\) and \(1.01\lesssim n\lesssim1.04\) [Fig.~\ref{fig:supp-sb}]. Within the lower filling
window, the quasiparticle director evolves from predominantly \(d_{x^2-y^2}\)-like (panels \encircled{1} and
\encircled{2}) through mixed (panel \encircled{3}) to predominantly \(d_{xy}\)-like (panel \encircled{4}). Filling-driven reorientation thus survives spontaneous altermagnetic order and quasiparticle
renormalization. The neutral sector becomes unstable at long wavelengths below the lower window and at finite \(\bq\) just
above it. For \(n\gtrsim1.05\), the transverse-spin sector acquires a negative spin stiffness, which indicates a tendency
towards a noncollinear modulation of the order. We draw physical conclusions only from the stable windows. We choose
\(U=6t'\) and \(V=1.5t'\) because the resulting stable filling window along the tested path spans the reorientation of the
quasiparticle director.

\suppsection{Lieb lattice with a nonmagnetic corner site}
\label{sec:supp-lieb}

\begin{figure}[t]
  \centering
  \includegraphics[width=\textwidth]{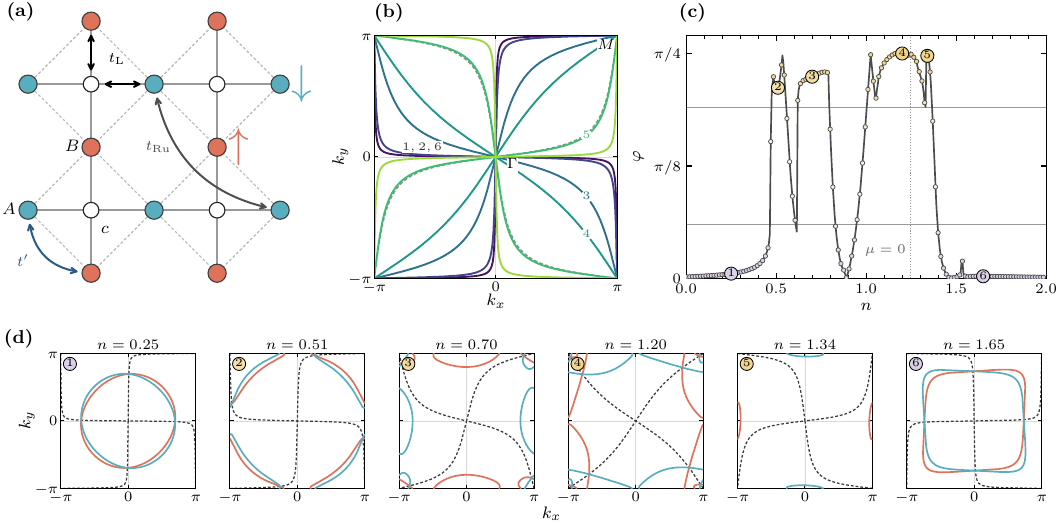}
  \caption{\textbf{Spin nematic director of the Lieb lattice with a nonmagnetic
  corner site.}
  (a)~Real-space lattice: corner sites \(c\) (white) on the \(C_4\) centres of
  the lattice of Fig.~\ref{fig:model}(a), and \(A\) (blue) and \(B\) (red) sites
  on the horizontal and vertical edges; the coloured arrows on one \(B\) and
  one \(A\) site mark the opposite exchange fields. Thin lines: bonds between \(c\) and its
  neighbours (solid) and the \(t'\) network (dashed). Double-headed arrows:
  \(t_{\mathrm L}\) (black) between \(c\) and an \(A\) and a \(B\) neighbour,
  \(t'\) (blue), and \(t_{\mathrm{Ru}}\) (grey; one \(A\)--\(A\) bond along
  \(\hat x-\hat y\) is shown, the \(B\)--\(B\) bonds run along \(\hat x+\hat y\)).
  (b)~Spin-degeneracy contours \(G_{\mathrm{Lieb}}(\bk,\mu)=0\) [Eq.~\eqref{eq:supp-lieb-G}] at
  the chemical potentials of the Fermi-surface panels in (d), numbered as
  there; contours 1, 2 and 6 lie close to the axes and share one label. Grey
  dashed: the \(\mu\)-independent nodal contour of the two-site model at
  \(\eta=0.2\pi\) (Fig.~\ref{fig:compass}), which coincides with contour~5
  (\(\mu\simeq t_{\mathrm L}\)) within the line width.
  (c)~Fermi-surface angle \(\varphi\) (symbols, coloured as in
  Fig.~\ref{fig:compass}) versus the filling \(n\) per site. Grey lines: class
  bounds \(0.06\pi\) and \(0.19\pi\). Dotted line: \(\mu=0\), where
  \(t_{\mathrm L}^2/\mu\) changes sign. The isolated spikes of \(\varphi\) occur
  at Fermi-surface reconstructions, where \(|\boldsymbol{\mathcal Q}|\) is small.
  (d)~Spin-resolved Fermi surfaces (orange: spin up; cyan: spin down) and
  \(G_{\mathrm{Lieb}}(\bk,\mu)=0\) (dashed) at the marked fillings.
  Parameters: \(t'=1\), \(\Delta=0.5t'\), \(t_{\mathrm L}=0.4t'\sin^2\eta\)
  (corner-site hopping) and \(t_{\mathrm{Ru}}=0.4t'\cos^2\eta\) with
  \(\eta=0.2\pi\), as in Fig.~\ref{fig:compass}; all three sites have zero
  on-site energy.}
  \label{fig:supp-lieb}
\end{figure}

An axial hopping of the type of \(t_{\mathrm L}\) in Eq.~\eqref{eq:supp-real-space-H} arises from virtual hopping through
an intermediate site, as in Lieb-lattice models~\cite{Brekke2023,Durrnagel2024Lieb}. We now include this site explicitly
and omit the direct axial bonds. A nonmagnetic site \(c\) is added at \(\br_c=\hat x/2\), a centre of the fourfold rotation,
with the same on-site energy as \(A\) and \(B\). In this section, \(t_{\mathrm L}\) denotes the hopping between \(c\) and its
two \(A\) neighbours along \(\hat x\) and two \(B\) neighbours along \(\hat y\) [Fig.~\ref{fig:supp-lieb}(a)]. In the basis
\((A,B,c)\),
\begin{equation}
H^{(3)}_s(\bk)=
\begin{pmatrix}
H^{AB}_s(\bk)&\mathbf w(\bk)\\
\mathbf w(\bk)^{T}&-\mu
\end{pmatrix},
\qquad
\mathbf w(\bk)=2t_{\mathrm L}
\begin{pmatrix}\cos(k_x/2)\\ \cos(k_y/2)\end{pmatrix},
\label{eq:supp-lieb-H3}
\end{equation}
where \(H^{AB}_s(\bk)\) is Eq.~\eqref{eq:supp-matrix-H} without the axial terms in \(\epsilon_A\) and \(\epsilon_B\). The
operator \(\tau_x\oplus1\) maps \(H^{(3)}_s(\bk)\) onto \(H^{(3)}_{-s}(C_4\bk)\). The combined fourfold symmetry of
Sec.~\ref{sec:supp-symmetry} is thus preserved, and for \(t_{\mathrm{Ru}}\neq0\) no mirror or glide line is restored.

For \(\mu\ne0\), the corner orbital can be eliminated exactly at the Fermi energy. The Fermi surfaces
\(\det H^{(3)}_s(\bk)=0\) coincide with those of the two-site model with
\begin{equation}
t_{\mathrm L}^{\mathrm{eff}}=\frac{t_{\mathrm L}^2}{\mu},
\qquad
t'\to t'+\frac{t_{\mathrm L}^2}{\mu},
\qquad
\mu\to\mu-\frac{2t_{\mathrm L}^2}{\mu}.
\label{eq:supp-lieb-renorm}
\end{equation}
The competition between the axial and diagonal harmonics thus acquires an explicit energy dependence. For the same reason,
the equivalence holds only for the Fermi surface, not for the band energies away from it, the filling, or the Fermi
velocities. For every \(\mu\), the spin-degeneracy condition follows from the determinants of the two spin blocks,
\begin{equation}
\det H^{(3)}_{+}(\bk)-\det H^{(3)}_{-}(\bk)=4\Delta\,G_{\mathrm{Lieb}}(\bk,\mu),
\qquad
G_{\mathrm{Lieb}}(\bk,\mu)=2\mu\,t_{\mathrm{Ru}}\sin k_x\sin k_y
+t_{\mathrm L}^2(\cos k_x-\cos k_y).
\label{eq:supp-lieb-G}
\end{equation}
A spin-degenerate point of the Fermi surface satisfies \(G_{\mathrm{Lieb}}(\bk,\mu)=0\) together with
\(\det H^{(3)}_s(\bk)=0\). For \(\mu\neq0\), \(G_{\mathrm{Lieb}}/\mu\) is the form factor \(g\) with the axial hopping
\(t_{\mathrm L}^{\mathrm{eff}}\), and the contours follow from Eq.~\eqref{eq:supp-nodal-branches}. The condition remains
regular at \(\mu=0\), where the downfolded representation becomes singular. In the two-site model, the hoppings alone fix
the nodal texture. Here the degeneracy contour on the Fermi surface moves with \(\mu\), while it always passes through
\(\Gamma\) and \(M\) [Eq.~\eqref{eq:supp-fixed-momenta}].

Far from the corner-orbital energy, the direct diagonal hopping dominates, and the nodal contours approach the crystal
axes. Near the corner-orbital energy, virtual hopping enhances the axial harmonic and rotates the nodes towards the
diagonals, which they reach at \(\mu=0\) [Fig.~\ref{fig:supp-lieb}(b)]. A sign change of \(\mu\) reflects the contours about
the diagonals, which the folded angle \(\varphi\) does not resolve. The director evolves accordingly, from predominantly
\(d_{xy}\) character near the band edges to extended \(d_{x^2-y^2}\)-like regions within the band of mainly corner-site character
[Fig.~\ref{fig:supp-lieb}(c)]. Its filling dependence reflects both the reshaping of the Fermi surface and the
energy-dependent nodal texture.

\suppsection{Magnonic director of the minimal model}
\label{sec:supp-magnon}

\suppsubsection{Chirality contrast and magnonic quadrupole}
\label{sec:supp-magnon-def}
The operation \([C_2\Vert C_{4z}]\) exchanges the sublattices \(A\) (spin down) and \(B\) (spin up) and with them the two
magnon chiralities. The spectral weights therefore obey
\(W_{+1}(C_{4z}\bq,\omega)=W_{-1}(\bq,\omega)\). The chirality contrast
\(\mathscr{C}(\bq,\omega)=W_{+1}(\bq,\omega)-W_{-1}(\bq,\omega)\) is even in \(\bq\) and odd under \(C_{4z}\), with the same two leading
harmonics as the electronic splitting, Eq.~\eqref{eq:splitting-general}. A sublattice-exchanging vertical mirror or glide
line fixes their ratio at all energies; otherwise it may depend on \(\omega\).

Since \(S^z\) is conserved, \(\chi^{-+}\) and \(\chi^{+-}\), matrices in sublattice space, describe at \(\omega>0\) the
excitations with \(\Delta S^z=+1\) and \(-1\). Both are contained in \(\chi^{-+}\), because
\(\operatorname{Im}\Tr\chi^{+-}(\bq,\omega)=-\operatorname{Im}\Tr\chi^{-+}(-\bq,-\omega)\). With
\(A(\bq,\omega)=-\pi^{-1}\operatorname{Im}\Tr\chi^{-+}(\bq,\omega)\), which is even in \(\bq\),
\begin{equation}
W_{+1}(\bq,\omega)=A(\bq,\omega),\qquad W_{-1}(\bq,\omega)=-A(\bq,-\omega),\qquad
\mathscr{C}(\bq,\omega)=A(\bq,\omega)+A(\bq,-\omega)\quad(\omega>0).
\label{eq:supp-chirality-contrast}
\end{equation}
The quadrupole \(\boldsymbol{\mathcal Q}_m\) of \(\mathscr{C}\) [Eq.~\eqref{eq:Qm-main}] and its folded angle \(\varphi_m\) are evaluated in
the reciprocal cell \(-\pi<q_x,q_y\le\pi\). Numerically, we integrate \(\mathscr{C}(\bq,\omega')\) over positive frequencies with
\(|\omega'-\omega|<0.05\,t'\).

For undamped magnons, \(W_s(\bq,\omega)=Z_s(\bq)\,\delta(\omega-\omega_s(\bq))\) with pole energy \(\omega_s\) and residue
\(Z_s\), and
\begin{equation}
\boldsymbol{\mathcal Q}_m(\omega)=\frac{1}{(2\pi)^2}\sum_{s=\pm}s\oint_{\mathcal C_s(\omega)}\frac{Z_s(\bq)}{|\boldsymbol v_s(\bq)|}
\begin{pmatrix}\cos2\theta_{\bq}\\ \sin2\theta_{\bq}\end{pmatrix}\dd\ell,\qquad
\mathcal C_s(\omega)=\{\bq:\omega_s(\bq)=\omega\},\quad \boldsymbol v_s=\nabla_{\bq}\omega_s .
\label{eq:supp-Qm-contour}
\end{equation}
\(\boldsymbol{\mathcal Q}_m\) thus compares the constant-energy contours of the two chiralities, as
\(\boldsymbol{\mathcal Q}\) compares the two Fermi surfaces, but with the weight \(Z_s/|\boldsymbol v_s|\). Slow magnons near
saddle points are enhanced, as in the density of states. Equation~\eqref{eq:Qm-main} needs no contours and also applies
to damped excitations. Up to the sublattice structure factor, \(\mathscr{C}\) is the chiral channel of polarized inelastic neutron
scattering~\cite{Issing2026Altermagnons}.

\suppsubsection{HF+RPA at half filling}
\label{sec:supp-magnon-rpa}
Figure~\ref{fig:magnon} is computed for Eq.~\eqref{eq:pauli-H} at \(n=1\) and \(U=8t'\) in the random-phase approximation
(RPA) on the self-consistent Hartree--Fock (HF) N\'eel state. The hoppings \(t_{\mathrm L}=0.375\,t'\) and
\(t_{\mathrm{Ru}}=0.425\,t'\) (\(\eta=0.24\pi\), \(t_0=0.8\,t'\)) give \(\Delta=U|m_A|/2=3.55\,t'\) with the sublattice moment
\(|m_A|=0.89\). The transverse susceptibility is \(\chi^{-+}=(1+U\chi_0^{-+})^{-1}\chi_0^{-+}\), with a negative static bare
susceptibility \(\chi_0^{-+}\) in our sign convention. Self-consistency guarantees the Goldstone mode at \(\bq=0\). The
magnon band has one pole per chirality at every \(\bq\) and extends to \(0.79\,t'\) at \(M\), far below the spin-flip
continuum at \(5.10\,t'\). The magnons are therefore undamped at this level.

The magnon density of states per unit cell,
\(\rho_m(\omega)=N^{-1}\sum_{\bq,s=\pm1}\delta(\omega-\omega_s(\bq))\) with \(N\) unit cells, counts every mode with unit
weight. The angle \(\varphi_m\) that colours it in Fig.~\ref{fig:magnon}(b) is instead obtained from the chirality-resolved
spectral weights through \(\boldsymbol{\mathcal Q}_m\). Near \(\Gamma\) the director is \(d_{xy}\)-like, because the diagonal exchange dominates the splitting
(Sec.~\ref{sec:supp-magnon-smallq}). The axial splitting separates the saddle points at \(X\) and \(Y=C_{4z}X\) into two
pairs, \(\omega_+(X)=\omega_-(Y)=0.61\,t'\) and \(\omega_-(X)=\omega_+(Y)=0.67\,t'\), producing the maxima of the magnon
density of states in Fig.~\ref{fig:magnon}(b). Slow magnons near these points enhance the axial quadrupole component. The
\(\Delta S^z=+1\) chirality dominates near \(X\) at the lower pair and near \(Y\) at the upper one, so the two contributions
have opposite signs. The axial component consequently reverses between the two pairs. There the contours are open across
the zone, and the director turns rapidly through a crystal diagonal and then a crystal axis. Near the band top the
contours close around \(M\), and \(d_{xy}\) character returns. The small quadrupole near the crossover makes its precise
energy and the classification near the lower saddle points sensitive to the energy resolution. The reversal of the axial
component persists. The different hopping parameters of Figs.~\ref{fig:compass} and~\ref{fig:magnon} reflect the different origins of the two
splittings. The electronic form factor \(g(\bk)\) depends linearly on the same-sublattice hoppings, whereas the leading superexchange
scales as \(J_i=4t_i^2/U\). An imbalance between the hopping amplitudes is therefore amplified in the exchange network, and
the magnon splitting relative to the bandwidth scales as \(t_0^2\). For the hoppings of Fig.~\ref{fig:compass} at \(U=8t'\),
the magnonic director remains \(d_{xy}\)-like over most of the band. The stronger and more comparable hoppings of
Fig.~\ref{fig:magnon} enhance the competition between the two harmonics and make the magnonic reorientation more
pronounced. For these hoppings, the electronic director of the doped metal with \(\Delta=0.5\,t'\) also passes through all
three classes.

Poles and residues are computed on a \(72\times72\) \(\bq\) grid (\(64\times64\) \(\bk\) mesh, \(T=0.005\,t'\)) and Fourier
interpolated to \(1200\times1200\) points. The broadening is \(0.01\,t'\) in Fig.~\ref{fig:magnon}(a), and the Gaussian width
of the density of states is \(0.005\,t'\).

\suppsubsection{Linear spin waves}
\label{sec:supp-magnon-lswt}
The localized-spin counterpart is the Heisenberg model
\(\mathcal H=\sum_{\langle ij\rangle}J_{ij}\boldsymbol S_i\cdot\boldsymbol S_j\), with each bond counted once,
antiferromagnetic \(J_1>0\) on the bonds of \(t'\), and \(J_{\mathrm L}=\kappa J_1\sin^2\eta\),
\(J_{\mathrm{Ru}}=\kappa J_1\cos^2\eta\) on those of \(t_{\mathrm L}\) and \(t_{\mathrm{Ru}}\). This phenomenological
parametrization is linear in the hoppings, unlike the strong-coupling mapping \(J\propto t^2/U\) of
Sec.~\ref{sec:supp-magnon-rpa}. Linear spin-wave theory about the collinear N\'eel state (\(A\) along \(-z\), \(B\) along
\(+z\)) gives
\begin{equation}
\omega_{\pm}(\bq)=\varepsilon_{\bq}\pm S\,g_J(\bq),\qquad
g_J(\bq)=J_{\mathrm L}(\cos q_x-\cos q_y)+2J_{\mathrm{Ru}}\sin q_x\sin q_y ,
\label{eq:supp-lswt}
\end{equation}
with \(\varepsilon_{\bq}=(\bar A_{\bq}^2-C_{\bq}^2)^{1/2}\),
\(\bar A_{\bq}=S\bigl[4J_1+\tfrac12\bigl(J_{AA}(\bq)+J_{BB}(\bq)\bigr)-J_{AA}(0)\bigr]\),
\(J_{AA}(\bq)=2J_{\mathrm L}\cos q_x+2J_{\mathrm{Ru}}\cos(q_x-q_y)\),
\(J_{BB}(\bq)=2J_{\mathrm L}\cos q_y+2J_{\mathrm{Ru}}\cos(q_x+q_y)\), and \(C_{\bq}=4SJ_1\cos\tfrac{q_x}{2}\cos\tfrac{q_y}{2}\).
The branch \(\omega_+\) lives mainly on the down sublattice \(A\) and carries \(\Delta S^z=+1\).

The signed splitting is \(\omega_+-\omega_-=2S\,g_J\), where \(g_J\) is the electronic form factor \(g\) of
Eq.~\eqref{eq:form-factors-main} with \(t\to J\). For \(J\propto t\), the nodal lines coincide with those of
Fig.~\ref{fig:compass}(b). The axial splitting again separates two pairs of saddle points,
\(\omega_+(X)=\omega_-(Y)=2.40\,J_1S\) and \(\omega_-(X)=\omega_+(Y)=2.95\,J_1S\) for \(\kappa=0.4\) and \(\eta=0.2\pi\).

\suppsubsection{Spin-wave quadrupole and small-\texorpdfstring{\(q\)}{q} limit}
\label{sec:supp-magnon-smallq}
Weighting the contours by arclength alone, as in Eq.~\eqref{eq:Q-main}, gives the spin-wave quadrupole
\begin{equation}
\boldsymbol{\mathcal Q}_{\mathrm{sw}}(\omega)=\sum_{s=\pm}s\oint_{\mathcal C_s(\omega)}
\begin{pmatrix}\cos2\theta_{\bq}\\ \sin2\theta_{\bq}\end{pmatrix}\dd\ell,\qquad
\varphi_{\mathrm{sw}}=\tfrac12\operatorname{atan2}\bigl(|\mathcal Q_{\mathrm{sw},x^2-y^2}|,|\mathcal Q_{\mathrm{sw},xy}|\bigr).
\label{eq:supp-magnon-Q}
\end{equation}
It depends only on the contour shape, whereas \(\boldsymbol{\mathcal Q}_m\) contains the weight \(Z_s/|\boldsymbol v_s|\).
Near \(\Gamma\), \(\varepsilon_{\bq}\simeq cq\) is isotropic and \(g_J\simeq q^2h(\theta)\) with
\(h(\theta)=-\tfrac12J_{\mathrm L}\cos2\theta+J_{\mathrm{Ru}}\sin2\theta\) and \(\theta\equiv\theta_{\bq}\). The splitting shifts
the contour radii by \(-sS\omega^2h(\theta)/c^3\), so that
\begin{equation}
\boldsymbol{\mathcal Q}_{\mathrm{sw}}=\frac{2\pi S\omega^2}{c^3}\begin{pmatrix}\tfrac12J_{\mathrm L}\\-J_{\mathrm{Ru}}\end{pmatrix},
\qquad \tan2\varphi_{\mathrm{sw},0}=\frac{J_{\mathrm L}}{2J_{\mathrm{Ru}}}
,
\label{eq:supp-magnon-smallq}
\end{equation}
the small-pocket limit of Eq.~\eqref{eq:phi-pocket} with \(t\to J\). The factor of two is geometric: at long wavelength a
bond contributes in proportion to its squared length, which is twice as large for the diagonal as for the axial bonds.
The angle stays finite as \(\omega\to0\), although \(\boldsymbol{\mathcal Q}_{\mathrm{sw}}\propto\omega^2\) vanishes.

\begin{figure*}[t]
  \centering
  \includegraphics[width=\textwidth]{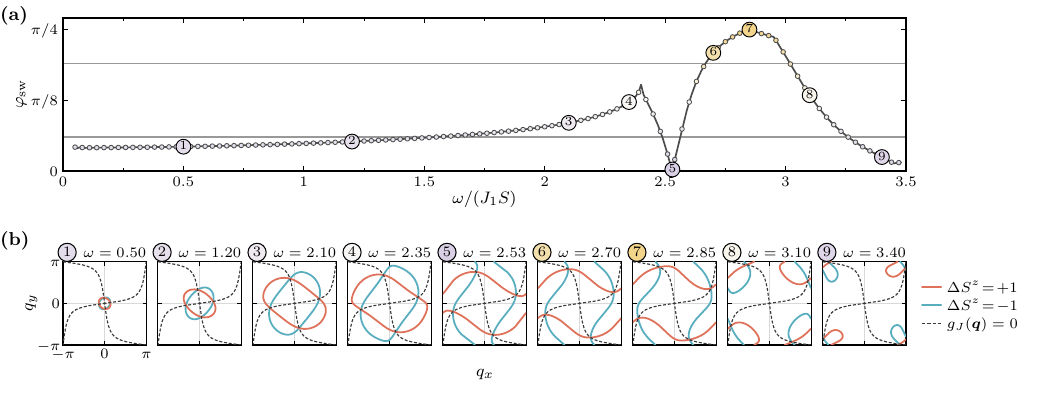}
  \caption{\textbf{Director of the spin-wave contours} (linear spin-wave theory, \(J_{\mathrm L}=\kappa J_1\sin^2\eta\),
  \(J_{\mathrm{Ru}}=\kappa J_1\cos^2\eta\), \(\kappa=0.4\), \(\eta=0.2\pi\)).
  (a)~Angle \(\varphi_{\mathrm{sw}}\) of the length-weighted quadrupole, Eq.~\eqref{eq:supp-magnon-Q}, versus magnon energy;
  colours and class bounds as in Fig.~\ref{fig:compass}(a), numbered discs at the energies of (b).
  (b)~Constant-energy contours of the \(\Delta S^z=+1\) (orange) and \(\Delta S^z=-1\) (cyan) branches of
  Eq.~\eqref{eq:supp-lswt} and nodal lines \(g_J(\bq)=0\) (dashed); energies in units of \(J_1S\); discs coloured by
  \(\varphi_{\mathrm{sw}}\).}
  \label{fig:supp-lswt}
\end{figure*}

As the excitation energy increases, the contours evolve from closed pockets around \(\Gamma\) to open lines and
subsequently close around \(M\) [Fig.~\ref{fig:supp-lswt}]. These reconstructions redistribute weight between the axial and
diagonal harmonics. Additional extrema of the folded angle arise when individual quadrupole components change sign, even
when the contour topology remains unchanged. The HF+RPA angle \(\varphi_m\) goes through the same sequence of classes
[Fig.~\ref{fig:magnon}(b)], with a different weight and different parameters.

\suppsubsection{Spin-current kernel}
\label{sec:supp-magnon-kernel}
For a constant magnon lifetime, magnons at energy \(\omega\) carry the chirality-resolved spin-current kernel
\(K^s_{ij}(\omega)=N^{-1}\sum_{\bq,n\in s}v_{n,i}(\bq)v_{n,j}(\bq)\,\delta(\omega-\omega_{n\bq})\) with
\(\boldsymbol v_n=\nabla_{\bq}\omega_n\). The contrast \(\Delta K=K^{+}-K^{-}\) is symmetric and traceless
(Sec.~\ref{sec:supp-conductivity-symmetry}). Its positive eigenvalue, where the \(\Delta S^z=+1\) magnons dominate, has the
axis
\begin{equation}
\theta_K=\tfrac12\operatorname{atan2}\bigl(2\Delta K_{xy},\,\Delta K_{xx}-\Delta K_{yy}\bigr),
\label{eq:supp-thetaK}
\end{equation}
defined modulo \(180^\circ\) and measured from \(\hat x\).

The kernel weights contour elements by the group speed at the direction of the group velocity, as \(\boldsymbol\sigma^z\)
does for electrons (Sec.~\ref{sec:supp-velocity-quadrupole}), whereas \(\boldsymbol{\mathcal Q}_{\mathrm{sw}}\) and
\(\boldsymbol{\mathcal Q}_m\) use the arclength and the pole residue over the group speed, respectively, at the polar angle of \(\bq\). A
mirror pins all three axes; without one, they need not agree. At small \(q\), to first order in
\(Sg_J/\varepsilon_{\bq}\),
\begin{equation}
\bigl(\Delta K_{xx}-\Delta K_{yy},\;2\Delta K_{xy}\bigr)=\frac{5S\omega^2}{2\pi c^2}
\bigl(-\tfrac12J_{\mathrm L},\;J_{\mathrm{Ru}}\bigr),
\qquad \tan2\theta_K=-\frac{2J_{\mathrm{Ru}}}{J_{\mathrm L}} .
\label{eq:supp-kernel-smallq}
\end{equation}
This anisotropy is opposite to that of Eq.~\eqref{eq:supp-magnon-smallq}: where the exchange stiffens the
\(\Delta S^z=+1\) branch, its contour is shorter but its magnons are faster. The geometric and transport axes are therefore
perpendicular at low energy, and \(\theta_K\) cannot be inferred from \(\varphi_{\mathrm{sw}}\) or \(\varphi_m\) alone. Between the two pairs of saddle points, the open contours favour propagation along a crystal axis, \(\hat y\) for
\(\Delta S^z=+1\). There \(\theta_K\) turns through \(\hat y\), and the transverse component \(\Delta K_{xy}\) changes sign.
For the HF+RPA magnons of Fig.~\ref{fig:magnon}, the principal axis rotates by approximately \(68^\circ\) between
\(\omega=0.1\,t'\) and \(0.75\,t'\). The spin waves of Fig.~\ref{fig:supp-lswt} give a similar rotation of about \(69^\circ\)
between \(0.50\) and \(3.40\,J_1S\).

A temperature gradient drives the spin current (constant lifetime \(\tau\), in units of \(\hbar\))
\[
j^z_i=-\tau\int\dd\omega\,\Delta K_{ij}(\omega)\,\partial_Tn_B(\omega)\,\partial_jT .
\]
It samples a range of excitation energies through the thermal weight \(\partial_Tn_B\). Its orientation follows from the
energy integral of the kernel and need not rotate with temperature as far as \(\theta_K\) does with energy. Electronic and magnonic responses share the same spin-group constraints, but their microscopic anisotropies are governed
by hopping amplitudes and exchange couplings, respectively. Their directors can therefore evolve differently, as
illustrated by \(\alpha\)-MnO\(_2\) below.

\suppsection{\texorpdfstring{\(\alpha\)-MnO\(_2\)}{α-MnO2}: magnetic configuration, spin group and first-principles bands}
\label{sec:supp-mno2-structure}
The density-functional theory (DFT) bands, the Wannier model and the force-theorem couplings of this section and of
Sec.~\ref{sec:supp-mno2-magnons} are computed with the full-potential local-orbital code FPLO~\cite{Koepernik1999}. The bands of Fig.~\ref{fig:mno2}(c,d), the symmetry checks, the optical
response (Sec.~\ref{sec:supp-optical}), the force-theorem couplings and the magnon spectra
(Sec.~\ref{sec:supp-mno2-magnons}) are computed from the resulting Wannier Hamiltonian.



\suppsubsection{Spin Laue groups with a free in-plane \texorpdfstring{\(d\)}{d}-wave splitting}
The spin Laue group of a collinear altermagnet is
\(\mathcal R_s=[E\Vert H]\cup[C_2\Vert G-H]\),
where \(H\) is the index-two subgroup of the
crystallographic Laue group \(G\) that preserves each
magnetic sublattice.
The elements of \(G-H\) exchange the sublattices
and reverse the sign of the spin splitting. Its in-plane orientation is fixed whenever
\(G-H\) contains a vertical mirror or an in-plane twofold axis. If inversion exchanged the sublattices, combining it
with the spin-only symmetry would give \(\mathcal{PT}\), the combination of spatial inversion and time reversal, and
forbid any splitting. Hence \(I\in H\), and \(H\) is an index-2 subgroup of the Laue group that contains \(I\).
The dihedral Laue groups are generated by inversion and in-plane twofold rotations. Since \(I\in H\), at least one such
rotation \(C_2\) must belong to \(G-H\), and so does the vertical mirror \(IC_2\), which fixes the in-plane orientation.
The same holds for \(m\bar3m\), where \(H=m\bar3\) and \(G-H\) contains the vertical mirrors normal to \([110]\) and
\([1\bar10]\). For the non-dihedral classes the index-2 subgroups containing \(I\) are listed in
Table~\ref{tab:supp-laue}. A horizontal mirror \(m_z\) leaves every in-plane angle invariant and decides only the \(k_z\)
parity of the splitting (Table~\ref{tab:supp-compass-groups}).

Only \(\slg\) has no mirror at all in \(G-H\) and an in-plane \(d\)-wave splitting even in \(k_z\):
\(H=\{E,I,C_{2z},m_z\}\), \(G-H=\{C_{4z}^\pm,S_{4z}^\pm\}\), and the magnetic point group is \(4'/m\) for moments along
\(c\). In the notation of Ref.~\cite{Smejkal2022}, the left superscript of each generator is the accompanying spin
operation: \(2\) for a spin rotation by \(\pi\) about an axis perpendicular to the moments, \(1\) for the identity. A
free orientation beyond this list requires spin--orbit coupling (SOC) (an in-plane N\'eel vector lowers \(4'/m\) to
\(2'/m'\)), strain, or noncollinear order.

\begin{table}[ht]
\centering
\caption{Non-dihedral Laue classes and their index-2 subgroups \(H\ni I\).}
\label{tab:supp-laue}
\begin{ruledtabular}
\begin{tabular}{lll}
Laue class & \(H\ni I\), index 2 & spin Laue group\\
\hline
\(\bar1\) & none & no altermagnet\\
\(2/m\) & \(\bar1\) & \({}^22/{}^2m\)\\
\(4/m\) & \(2/m\) (unique) & \(\slg\)\\
\(\bar3\) & none & no altermagnet\\
\(6/m\) & \(\bar3\) & \({}^26/{}^2m\)\\
\(m\bar3\) & none (only \(23\), which lacks \(I\)) & no altermagnet\\
\end{tabular}
\end{ruledtabular}
\end{table}

\begin{table}[ht]
\centering
\caption{Spin Laue groups whose spin-splitting orientation is not fixed by symmetry.}
\label{tab:supp-compass-groups}
\begin{ruledtabular}
\begin{tabular}{lll}
spin Laue group & splitting & in-plane spin conductivity\\
\hline
\({}^22/{}^2m\) & \(k_z(ak_x+bk_y)\) & none (free axis only in \(\sigma^z_{xz},\sigma^z_{yz}\))\\
\(\slg\) & \(a(k_x^2-k_y^2)+2bk_xk_y\) & both harmonics, free orientation\\
\({}^26/{}^2m\) & \(k_zk_\perp^3\cos3(\phi-\phi_0)\) & none\\
\end{tabular}
\end{ruledtabular}
\end{table}

\suppsubsection{Structure and C2 configuration}
Hollandite \(\alpha\)-MnO\(_2\) (\(I4/m\)) consists of double chains of edge-sharing MnO\(_6\) octahedra along \(c\) that
share corners and enclose \(2\times2\) tunnels. We use the neutron structure 1514116 of the Crystallography Open Database
(COD)~\cite{Grazulis2012COD} (\(a=9.7876\,\)\AA, \(c=2.865\,\)\AA; Mn\(_{0.98}\)O\(_2\) treated as MnO\(_2\), not relaxed).
The Mn sublattice has three short exchange paths: \(J_1\) along the column (\(2.865\,\)\AA, edge sharing), \(J_2\) between
the two columns of a double chain (\(2.908\,\)\AA, edge sharing) and \(J_3\) at the corners (\(3.425\,\)\AA), with 2, 2 and
4 bonds per Mn. In the C2 configuration, ferromagnetic double chains alternate \(+,-,+,-\) around each tunnel
[Fig.~\ref{fig:mno2}(a)]; the order has \(q=0\) and spin Laue group \(\slg\), with \(C_{4z}^\pm\) and \(S_{4z}^\pm\) about
the tunnel axes in \(G-H\). The in-plane projection of the \(J_2\) bond of a spin-up double chain points along
\(139.1^\circ\) from \(a\), \(4.1^\circ\) away from the diagonal (\(C_{4z}\) maps it to \(49.1^\circ\) for the spin-down
chain): this pinwheel arrangement of the double chains removes all vertical mirrors.

C2 is the lowest of the collinear configurations compared in the generalized gradient approximation (GGA)\(+U+J\)
\cite{Cockayne2012MnO2} and in DFT, DFT\(+U\) and DFT\(+U+V\)~\cite{Mahajan2022MnO2} calculations and is used in a recent
defect study~\cite{Sharma2026MnO2}; hybrid functionals and Perdew--Burke--Ernzerhof (PBE)\(+U\) at larger \(U\) favour
ferromagnetism~\cite{Crespo2013MnO2}. C2 order has not been established experimentally in pristine \(\alpha\)-MnO\(_2\), and
all material results of this work are conditional on it. Neutron diffraction on potassium-rich cryptomelane, a doped
relative, finds incommensurate magnetic modulations~\cite{NagleCocco2026Cryptomelane}, and a classical exchange model on
the hollandite lattice has incommensurate helical ground states in part of its parameter space
\cite{Mandal2014Hollandite}.

\suppsubsection{First-principles calculations}
We use FPLO (version 22.02)~\cite{Koepernik1999} in the scalar-relativistic mode without SOC, with the PBE generalized
gradient approximation~\cite{Perdew1996PBE}, the default FPLO basis (extension level 1, with Mn-\(3s\), \(3p\) and
O-\(1s\), \(2s\) as semicore valence states) and density and potential expanded up to \(\ell_{\max}=4\). The C2
configuration is set up in the 12-atom primitive cell of the body-centred lattice in space group \(I112/m\), the subgroup
of \(I4/m\) that keeps the spin sublattices, with two inequivalent Mn sites carrying opposite moments along the global
quantization axis (structure as above, not relaxed). Brillouin-zone integrals use the
tetrahedron method on a \(12\times12\times12\) subdivision of the primitive reciprocal-lattice vectors, and the
self-consistency cycle is converged in the density (tolerance \(10^{-6}\)) and in the total energy (tolerance
\(10^{-8}\,\)Ha). A \(24\times24\times24\) subdivision reproduces total energy, moments and bands.

Correlations of the Mn-\(3d\) shell are included by the local spin-density approximation plus \(U\) (LSDA\(+U\)) in the fully localized (atomic) limit
\cite{Czyzyk1994,Liechtenstein1995}, with a self-consistent occupation matrix obtained by FPLO's orthogonal projection onto
the local Mn-\(d\) orbitals of the basis (the \(3d\) orbital together with its \(4d\) polarization partner, the FPLO
default) and Slater integrals \(F^0=U=3\,\mathrm{eV}\), \(F^2=F^4=0\). Without Hund's coupling this functional coincides
with the simplified rotationally invariant form with \(U_{\mathrm{eff}}=U\)~\cite{Dudarev1998}. The PBE\(+U\) cycle is
started from the converged PBE density of the C2 state. Band gap and splitting magnitudes in PBE\(+U\) depend on \(U\) and
on the choice of correlated orbitals (Quantum ESPRESSO~\cite{Giannozzi2009QE} with ortho-atomic projectors gives visibly different valence bands at the same
\(U\)), so we use the bands only for the symmetry-controlled features below; they are the same at \(U=2\,\mathrm{eV}\).

The bands of Fig.~\ref{fig:mno2}(c,d) are computed non-self-consistently from the converged density along
\(\Gamma\)--\(M\)--\(X\)--\(\Gamma\), with \(M=(2\pi/a,0,0)\) on the crystal axis and \(X=(\pi/a,\pi/a,0)\) on the
diagonal, and then along \(k_z\) from \(\Gamma\) to \((0,0,2\pi/c)\). In the body-centred lattice this end point is
equivalent to \(M\), from which it differs by the reciprocal-lattice vector \((2\pi/a,0,-2\pi/c)\), and the line crosses the
zone boundary at \(Z=(0,0,\pi/c+\pi c/a^2)\). This segment, labelled \(\Gamma\)--\(Z\)--\(M\), is drawn compressed by a
factor \(0.3\). Energies are measured from the valence-band maximum of the full Brillouin zone, which lies
\(9\,\mathrm{meV}\) above the highest valence state on the path.

\suppsubsection{Wannier model and symmetry verification}
The Mn-\(d\) and O-\(p\) bands are described by a 44-orbital model per spin of projective Wannier functions as implemented
in FPLO~\cite{Koepernik2023Wannier}: the five \(3d\) orbitals of each of the four Mn, in local octahedral frames, and the
three \(2p\) orbitals of each of the eight O, in global axes. They are projected from the Kohn--Sham states in an energy
window from \(9.5\,\mathrm{eV}\) below to \(5.5\,\mathrm{eV}\) above the conduction-band minimum, with edges smoothed over
\(1\,\mathrm{eV}\), on the \(\bk\) mesh of the self-consistent calculation; hoppings are kept up to a distance of
\(100\,a_0\) and down to \(10^{-5}\,\mathrm{eV}\). Of the 44 bands per spin, 30 are occupied. The manifold is well
separated from the bands above and below it, and the model reproduces the DFT bands of the manifold along the band path
within numerical accuracy. We evaluate the model in the atomic gauge,
\(H_{ij}(\bk)=\sum_{\boldsymbol R}H_{ij}(\boldsymbol R)\,e^{i\bk\cdot(\boldsymbol R+\boldsymbol\tau_j-\boldsymbol\tau_i)}\)
with Wannier centres \(\boldsymbol\tau\), which gives the position-operator velocities and dipoles; its eigenvalues are
those of the periodic gauge.

We test the point operations \(g\) on random in-plane \(\bk\) at \(k_z=0\) and \(\pi/c\), comparing \(E_s(g\bk)\) with
\(E_s(\bk)\) for \(g\in H\) and with \(E_{-s}(\bk)\) for \(g\in G-H\), for all bands of the model. Inversion, \(C_{2z}\)
and \(m_z\) belong to the space group \(I112/m\) of the calculation and hold exactly. \(C_{4z}^\pm\in G-H\), which the
calculation does not impose, holds within the Wannier accuracy. Every vertical mirror (\(m_x\), \(m_y\), \(m_{xy}\),
\(m_{x\bar y}\)) is broken on the scale of the spin splitting itself, both as a spin-preserving and as a spin-exchanging
operation. No residual symmetry therefore fixes the orientation of the electronic splitting.

\begin{figure}
    \centering
    \includegraphics{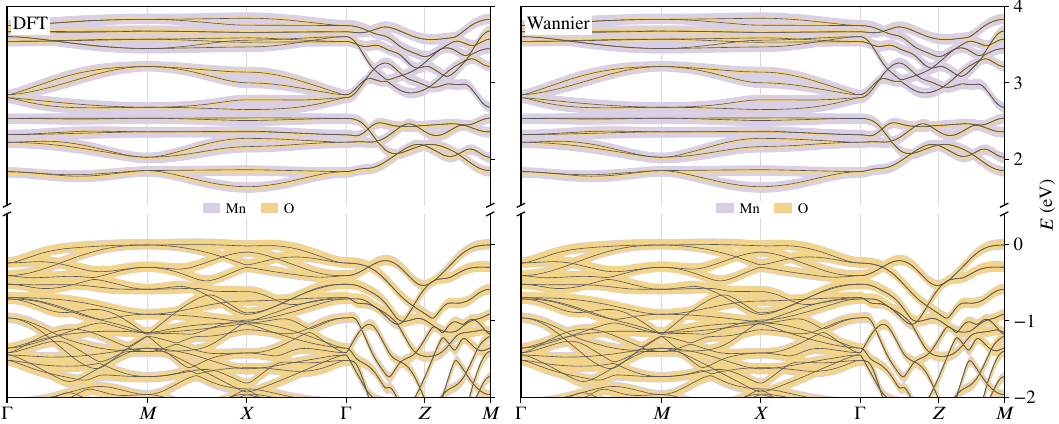}
    \caption{\textbf{Orbital character of the C2 electronic bands.} PBE+$U$ (left) and Wannierized band structure of \ch{MnO2} in the C2 magnetic state, indicating the Mn-\(3d\) (purple) and O-\(2p\) (yellow) band character.}
    \label{fig:fatbands}
\end{figure}

\suppsubsection{Spin-split bands}
A momentum-dependent spin splitting of antiferromagnetic \(\alpha\)-MnO\(_2\) was reported in Ref.~\cite{Noda2016MnO2}.
For C2 order at \(U=3\,\mathrm{eV}\) [Fig.~\ref{fig:mno2}(c,d)] the compound is insulating. On the band path the top of the
spin-up valence band lies on the zone-boundary line \(M\)--\(X\) and the bottom of the spin-up conduction band at \(X\); for
spin down the band edges lie at the \(C_{4z}\)-related positions, on \(M\)--\(X'\) and at
\(X'=C_{4z}X=(\pi/a,-\pi/a,0)\). The lowest conduction band is strongly split at \(X\), on the diagonal, and weakly but
finitely along the axis \(\Gamma\)--\(M\). The highest valence band is split on all in-plane segments, and the splitting
of the \(d\)--\(p\) manifold is largest on \(M\)--\(X\) and \(X\)--\(\Gamma\).

The finite splittings on the axis and on the diagonal rule out nodes pinned to these lines, as a vertical mirror or glide
would enforce. The bands remain degenerate along the \(C_4\)-invariant line \(\Gamma\)--\(Z\)--\(M\) (to numerical
precision); elsewhere the nodal surfaces pass through \(\Gamma\) and \(M\) at angles not fixed by symmetry. The
splitting of a single band along two lines does not isolate the lattice Fourier coefficients \(a\) and \(b\) of
Eq.~\eqref{eq:splitting-general}, because it also contains higher harmonics and depends on \(k_z\).

\suppsection{Optical director of \texorpdfstring{\(\alpha\)-MnO\(_2\)}{α-MnO2}}
\label{sec:supp-optical}
For independent particles, light with in-plane linear polarization \(\boldsymbol e=(\cos\alpha,\sin\alpha)^{T}\) and photon
energy \(\hbar\omega\) creates electron--hole pairs of spin \(s\) at a golden-rule rate proportional to
\(\boldsymbol e^{T}\mathcal R^s\boldsymbol e\), with the generation-rate tensor
\begin{equation}
\mathcal R^s_{ij}(\hbar\omega)=\frac1N\sum_{\bk,v,c}\operatorname{Re}\bigl[r^s_{vc,i}(\bk)\,r^s_{cv,j}(\bk)\bigr]\,
\delta\bigl(E^s_{c\bk}-E^s_{v\bk}-\hbar\omega\bigr).
\label{eq:supp-optical-R}
\end{equation}
Here \(\boldsymbol r^s_{cv}=\boldsymbol v^s_{cv}/[i(E^s_c-E^s_v)]\) are the interband dipole matrix elements between occupied
(\(v\)) and empty (\(c\)) bands, with \(\boldsymbol v^s_{cv}=\langle c|\partial_{\bk}H^s|v\rangle\) (\(\hbar=1\)). Without SOC, optical excitation connects occupied and empty states of the same spin at fixed momentum. Changing the photon
energy redistributes the dipole-weighted transitions in momentum space and thereby changes the relative contributions of
the two quadrupolar harmonics. Each photoexcited electron leaves a hole in the same spin block, so the spin imbalance
considered here refers to the conduction electrons. Spin-selective absorption in altermagnets is discussed in
Refs.~\cite{Weber2024RuO2Optical,Ezawa2026Jerk}.

By the symmetry argument of Sec.~\ref{sec:supp-conductivity-symmetry}, \(\mathcal R^\uparrow+\mathcal R^\downarrow\) is
isotropic in the plane and \(\Delta\mathcal R=\mathcal R^\uparrow-\mathcal R^\downarrow\) is traceless. The photoexcited
conduction electrons have the spin polarization
\begin{equation}
P(\alpha)=\frac{\boldsymbol e^{T}\Delta\mathcal R\,\boldsymbol e}
{\boldsymbol e^{T}(\mathcal R^\uparrow+\mathcal R^\downarrow)\boldsymbol e}
=P_{\max}\cos2(\alpha-\theta_{\mathrm{opt}}),\qquad
\theta_{\mathrm{opt}}=\tfrac12\operatorname{atan2}\bigl(2\Delta\mathcal R_{xy},\,\Delta\mathcal R_{xx}-\Delta\mathcal R_{yy}\bigr),
\end{equation}
with \(P_{\max}=[(\Delta\mathcal R_{xx}-\Delta\mathcal R_{yy})^2+(2\Delta\mathcal R_{xy})^2]^{1/2}/
\operatorname{tr}(\mathcal R^\uparrow+\mathcal R^\downarrow)\). Light polarized along \(\theta_{\mathrm{opt}}\) (modulo
\(180^\circ\)) maximizes the excess of spin-up over spin-down conduction electrons. The folded angle
\begin{equation}
\varphi_{\mathrm{opt}}=\tfrac12\operatorname{atan2}\bigl(|\Delta\mathcal R_{xx}-\Delta\mathcal R_{yy}|,\,2|\Delta\mathcal R_{xy}|\bigr)
\in[0,\pi/4]
\label{eq:supp-phi-opt}
\end{equation}
classifies the quadrupolar character, while \(\theta_{\mathrm{opt}}\) resolves the orientation and the sense of its
reorientation. Both describe photocarrier generation, not Kerr or Faraday rotation.

\begin{figure}[t]
\centering
\includegraphics[width=0.92\textwidth]{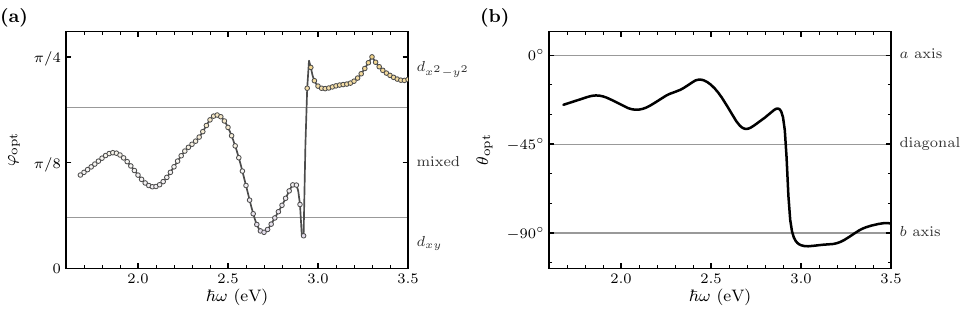}
\caption{\textbf{Optical director of photocarriers in
\(\alpha\)-MnO\(_2\).} Optical director of photocarriers in undoped \(\alpha\)-MnO\(_2\) (C2, \(U=3\,\mathrm{eV}\)). (a)~Folded angle
\(\varphi_{\mathrm{opt}}\), Eq.~\eqref{eq:supp-phi-opt}, between \(1.68\) and \(3.5\,\mathrm{eV}\); symbols coloured by
\(\varphi_{\mathrm{opt}}\) on the scale of Fig.~\ref{fig:compass}, grey lines: class bounds \(0.06\pi\) and \(0.19\pi\).
(b)~Unfolded orientation \(\theta_{\mathrm{opt}}\) (modulo \(180^\circ\), continuous in \(\hbar\omega\)); grey lines: \(a\) axis,
diagonal and \(b\) axis. Grid \(48\times24\times24\), \(\sigma=50\,\mathrm{meV}\).}
\label{fig:supp-optical}
\end{figure}

We evaluate \(\mathcal R^s\) at \(T=0\) from the Wannier Hamiltonian of Sec.~\ref{sec:supp-mno2-structure}, with a position
operator diagonal in the Wannier basis and photon-energy steps of \(10\,\mathrm{meV}\); Fig.~\ref{fig:supp-optical} gives the
momentum grid and the Gaussian broadening \(\sigma\). Quasiparticle, excitonic, and local-field corrections are not included,
so absolute transition energies inherit the uncertainty of the band gap. Figure~\ref{fig:supp-optical} shows that the incident linear polarization maximizing the excess of spin-up conduction
electrons differs by approximately \(71^\circ\) between \(1.68\) and \(3.00\,\mathrm{eV}\). Near the absorption edge, the
response is strongly spin selective. Most of the reorientation occurs near \(2.9\,\mathrm{eV}\), where both quadrupolar
components become small and the spin selectivity is suppressed. The orientations on either side of this crossover are
robust against variations of the momentum grid and broadening, while its detailed evolution depends on the energy
resolution.

\suppsection{Magnons of \texorpdfstring{\(\alpha\)-MnO\(_2\)}{α-MnO2} and the approximate exchange mirror}
\label{sec:supp-mno2-magnons}

\suppsubsection{Exchange couplings and spin waves}
The magnetic force theorem~\cite{Liechtenstein1987}, applied to the FPLO Wannier model of
Sec.~\ref{sec:supp-mno2-structure} (\(U=3\,\mathrm{eV}\)), gives 62 Mn--Mn bonds up to \(6.05\,\)\AA\
(Table~\ref{tab:supp-mno2-J}). We evaluate
\begin{equation}
J_{ij}(\boldsymbol R)S^2=-\frac{s_is_j}{2\pi}\operatorname{Im}\int_{\mathcal C}\dd z\,
\Tr\bigl[\Delta_i\,G^\uparrow_{ij}(\boldsymbol R,z)\,\Delta_j\,G^\downarrow_{ji}(-\boldsymbol R,z)\bigr],
\end{equation}
with the on-site exchange-splitting blocks \(\Delta_i=H^\uparrow_{ii}-H^\downarrow_{ii}\) of the five Mn-\(3d\) Wannier
functions of site \(i\), signed in the global spin frame, the inter-site Green functions
\(G^s_{ij}(\boldsymbol R,z)=\langle\boldsymbol0i|(z-H^s)^{-1}|\boldsymbol Rj\rangle\), and the sign \(s_i=\pm1\) of the
moment on site \(i\). With this convention, \(J>0\) is antiferromagnetic for parallel and antiparallel pairs alike. The
contour \(\mathcal C\) is a semicircle in the upper half plane from \(1\,\mathrm{eV}\) below the bottom of the \(d\)--\(p\)
manifold to mid-gap, with 128 Gauss--Legendre points, and \(G^s\) is summed over a \(16\times16\times16\) grid of the
primitive cell. \(J_1\) and \(J_2\) are ferromagnetic and \(J_3\) antiferromagnetic, so all three short bonds are satisfied
in C2. The table quotes the energy scale \(JS^2\) of a bond between classical moments. The spin Hamiltonian
\(\mathcal H=\tfrac12\sum_{ij\boldsymbol R}J_{ij}(\boldsymbol R)\,\boldsymbol S_i(0)\cdot\boldsymbol S_j(\boldsymbol R)\)
contains \(J_{ij}=(JS^2)_{ij}/S^2\) with \(S=3/2\), each bond counted once. We solve it in linear spin-wave theory (LSWT) with
four Mn per primitive cell. Because \(S^z\) is conserved, the spin-wave problem separates into sectors with
\(\Delta S^z=\pm1\), which fixes the chirality of each mode. The C2 state is stable (real frequencies on a \(16^3\) grid and
along the band path), with a magnon bandwidth of \(32.8\,\mathrm{meV}\).

\begin{figure}[t]
\centering
\includegraphics[width=\textwidth]{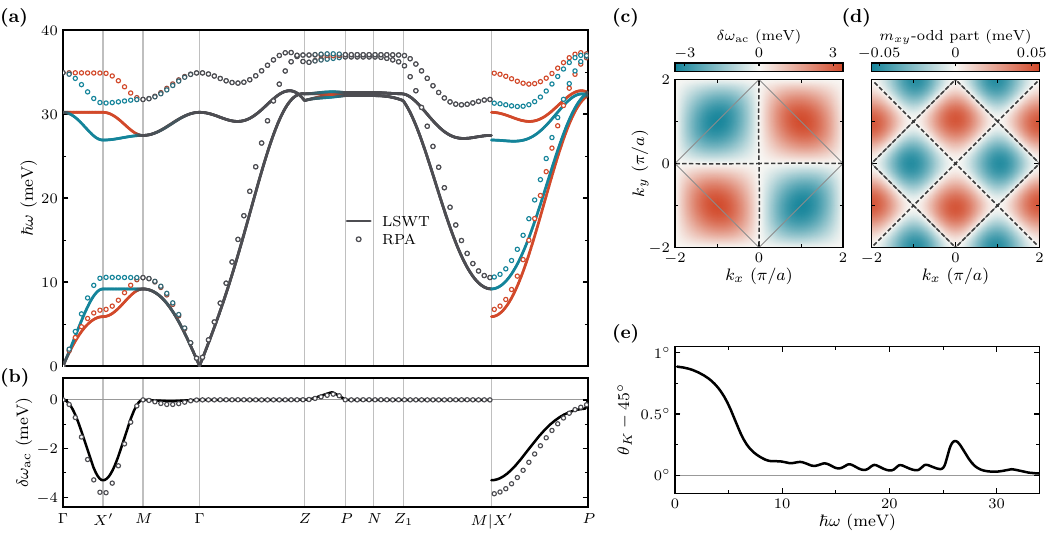}
\caption{\textbf{Magnons and the approximate exchange mirror
in C2 \(\alpha\)-MnO\(_2\).} Magnons of C2 \(\alpha\)-MnO\(_2\) (\(U=3\,\mathrm{eV}\)). (a)~Linear spin-wave theory (LSWT) on the force-theorem couplings
(lines) and transverse RPA of the Wannier model (circles) along the body-centred-tetragonal path, with
\(X'=(\pi/a,-\pi/a,0)\) and \(M=(2\pi/a,0,0)\) as in Fig.~\ref{fig:mno2}; orange: \(\Delta S^z=+1\); cyan: \(\Delta S^z=-1\);
dark grey: both chiralities overlap. (b)~Acoustic chirality splitting \(\delta\omega_{\mathrm{ac}}=\omega_+-\omega_-\) on the same path
(line: LSWT; circles: RPA). (c)~\(\delta\omega_{\mathrm{ac}}\) at \(k_z=0\) (LSWT) with its nodal lines (dashed); grey: zone
boundary. (d)~Its part odd under the diagonal mirror \(m_{xy}\),
\(\tfrac12[\delta\omega_{\mathrm{ac}}(k_x,k_y)
-\delta\omega_{\mathrm{ac}}(k_y,k_x)]\), which vanishes identically for the network up to
\(5.05\,\)\AA. (e)~Deviation of the principal axis \(\theta_K\) of the chirality-resolved magnon spin-current kernel from
the diagonal versus energy (\(N=32\), \(\sigma=0.6\,\mathrm{meV}\)); grey line: mirror-symmetric networks.}
\label{fig:supp-mno2-magnon}
\end{figure}

The transverse RPA of the FPLO Wannier model (vertex \(O_i^+=c^\dagger_\uparrow\Delta_ic_\downarrow\), interaction fixed by the
Goldstone mode, a common pole offset of \(0.002\,\mathrm{meV}\) removed) reproduces the magnon branches and the sign of the
chirality splitting obtained from LSWT [Fig.~\ref{fig:supp-mno2-magnon}(a,b)]. Its energies are higher, by up to
\(1.4\,\mathrm{meV}\) for the in-plane acoustic branches and by up to \(4.7\,\mathrm{meV}\) (\(16\%\)) for the optical branches
and along \(k_z\). The magnons lie below the spin-flip continuum and are therefore undamped at this level. Because several three-dimensional branches overlap in energy, we characterize the magnons by the principal axis
\(\theta_K\) of the chirality-resolved spin-current kernel \(\Delta K=K^{+}-K^{-}\) [Eq.~\eqref{eq:supp-thetaK}; in-plane
components] rather than by the quadrupole \(\boldsymbol{\mathcal Q}_m\) used for the minimal model. \(\Delta K\) is evaluated
with finite-difference velocities on \(N^3\) grids of the primitive cell and a Gaussian broadening \(\sigma\).

\begin{table}[ht]
\centering
\caption{Force-theorem Mn--Mn couplings of C2 \(\alpha\)-MnO\(_2\) (FPLO, PBE\(+U\), \(U=3\,\mathrm{eV}\); \(J>0\) antiferromagnetic,
mean over the bonds of a shell), listed as \(JS^2\); the spin Hamiltonian uses \(J=(JS^2)/S^2\) with \(S=3/2\).
Number of bonds per Mn.}
\label{tab:supp-mno2-J}
\begin{ruledtabular}
\begin{tabular}{lcccl}
\(d\) (\AA) & \(JS^2\) (meV) & bonds/Mn & spins & remark\\
\hline
\(2.865\) & \(-4.81\) & 2 & \(\uparrow\uparrow\) & \(J_1\), column (\(c\))\\
\(2.908\) & \(-6.70\) & 2 & \(\uparrow\uparrow\) & \(J_2\), double chain\\
\(3.425\) & \(+3.88\) & 4 & \(\uparrow\downarrow\) & \(J_3\), corner\\
\(4.40\) & \(-0.24\) & 1 & \(\uparrow\uparrow\) & \\
\(4.99\) & \(-1.18\) & 2 & \(\uparrow\uparrow\) & \\
\(5.09\) / \(5.33\) & \(-0.08\) / \(-0.23\) & 2 / 2 & \(\uparrow\downarrow\) & twist-split pair\\
\(5.25\) & \(+0.01\) & 2 & \(\uparrow\uparrow\) & \\
\(5.31\) & \(+0.02\) & 4 & \(\uparrow\downarrow\) & \\
\(5.73\) & \(+0.73\) & 2 & \(\uparrow\uparrow\) & \(2c\)\\
\(5.84\) / \(6.05\) & \(-0.21\) / \(-0.20\) & 4 / 4 & \(\uparrow\downarrow\) & twist-split pair\\
\end{tabular}
\end{ruledtabular}
\end{table}

\suppsubsection{Approximate mirror of the exchange network}
The magnon spectrum of an isotropic Heisenberg Hamiltonian is determined by the connectivity and strengths of the exchange
bonds, \(\{J_{ij}(\boldsymbol R)\}\). Including the atomic positions \(\boldsymbol\tau_i\) in the Fourier phases of the bosons
multiplies them by \(e^{i\bq\cdot\boldsymbol\tau_i}\), a change of basis that leaves the spin-wave energies unchanged. A
symmetry of the labelled exchange network can therefore constrain the magnon dispersion even when the corresponding
operation is absent from the crystal structure. Precisely, let a permutation \(\pi\) of the four sublattices, combined with
a point operation \(g\) of the Bravais lattice, map the network onto itself,
\(J_{\pi(i)\pi(j)}(g\boldsymbol R+\boldsymbol t_{ij})=J_{ij}(\boldsymbol R)\), with lattice vectors \(\boldsymbol t_{ij}\) that
return the bond to the chosen unit cell. The spectrum then obeys \(\omega_{c'}(g\bq)=\omega_c(\bq)\) for the chiralities
\(c=\pm1\), with \(c'=-c\) if \(\pi\) exchanges the spin sublattices and \(c'=c\) otherwise.

In C2 \(\alpha\)-MnO\(_2\), the dominant exchange network has such additional symmetries. All shells up to \(5.05\,\)\AA,
including \(J_1\), \(J_2\), and \(J_3\), are invariant under \(4/mmm\). The diagonal mirror \(m_{xy}\) preserves each chirality,
and the axial mirrors \(m_x\) and \(m_y\) exchange the two chiralities. Together these symmetries enforce a \(d_{xy}\)-like
splitting with nodes along the crystal axes and pin the principal axes of the magnon spin-current kernel to the diagonals.
The pinwheel distortion enters through the weak inequivalence of more distant exchange paths, the twist-split pairs at
\(5.09/5.33\,\)\AA\ and \(5.84/6.05\,\)\AA\ (Table~\ref{tab:supp-mno2-J}). Their energy scales \(|J|S^2\le0.23\,\mathrm{meV}\)
are small compared with \(|J_2|S^2=6.70\,\mathrm{meV}\), so the additional mirror is only weakly broken. This argument
concerns the effective Mn-only Heisenberg model.

\suppsubsection{Near pinning of the magnon response}
To isolate the effect of mirror breaking, we compare the full exchange network with two mirror-symmetric limits, obtained
by equalizing the twist-split exchange pairs [\(J(5.33)\to J(5.09)\) and \(J(6.05)\to J(5.84)\)] or by retaining only bonds up
to \(5.05\,\)\AA. The acoustic chirality splitting is pronounced along the diagonals, where it reaches
\(3.30\,\mathrm{meV}\), and strongly suppressed along the crystal axes [Fig.~\ref{fig:supp-mno2-magnon}(b,c)]. Its component
odd under \(m_{xy}\) is at most \(0.05\,\mathrm{meV}\) at \(k_z=0\) [Fig.~\ref{fig:supp-mno2-magnon}(d)] and vanishes in the
mirror-symmetric limits.


For the full exchange network, the principal axis \(\theta_K\) remains within \(0.9^\circ\) of the diagonal throughout the
magnon band [Fig.~\ref{fig:supp-mno2-magnon}(e)]; changing the momentum grid (\(N=24\), \(40\)) or the broadening
(\(\sigma=0.3\,\mathrm{meV}\)) shifts it by at most \(0.2^\circ\). Both mirror-symmetric networks give \(\theta_K=45^\circ\). The
weak deviation from the diagonal therefore originates from the inequivalence of the distant exchange paths. In the minimal
model, the axis of the same velocity-weighted kernel rotates by about \(68^\circ\) with energy
(Sec.~\ref{sec:supp-magnon-kernel}). In C2 \(\alpha\)-MnO\(_2\), the dominant exchange network nearly pins it, although no
mirror constrains the electronic states of the same compound.


\end{document}